%% file: 0_main.tex
\PassOptionsToPackage{dvipsnames, table,xcdraw}{xcolor}
\documentclass[sigconf]{acmart}
\usepackage{multirow}
\usepackage{fancyvrb}
\usepackage{fvextra}
\usepackage[most]{tcolorbox}
\usepackage{graphicx}
\usepackage[]{subcaption}

\usepackage{longtable}

\AtBeginDocument{%
  }

\copyrightyear{2027}
\acmYear{2027}
\setcopyright{cc}
\setcctype{by-nc-nd}
\acmConference[CHI '27]{Proceedings of the 2027 CHI Conference on Human Factors in Computing Systems}{May 10--14, 2027}{Pittsburgh, PA, USA}
\acmBooktitle{Proceedings of the 2027 CHI Conference on Human Factors in Computing Systems (CHI '27), May 10--14, 2027, Pittsburgh, PA, USA}
\acmDOI{10.1145/3856830.3876583}
\acmISBN{979-8-4007-3071-9/2027/05}

\begin{document}

\newcommand{\change}[1]{{\color{black}#1}}

\title{How Does Value-Aligned AI Writing Assistance Impact Conversational Outcomes on Divisive Topics?}

\author{Farhana Shahid}
 \affiliation{
   \institution{Cornell University}
   \city{Ithaca}
   \country{United States}
   }
\email{fs468@cornell.edu}
\orcid{0000-0003-3004-7099}

\author{Maximilian Dittgen}
 \affiliation{
   \institution{Cornell University}
   \city{Ithaca}
   \country{United States}
   }
\email{myd4@cornell.edu}
\orcid{0009-0009-1389-051X}

\author{Stella Zhang}
 \affiliation{
   \institution{Cornell University}
   \city{Ithaca}
   \country{United States}
   }
\email{jz766@cornell.edu}
\orcid{0009-0005-7586-967X}

\author{Aditya Vashistha}
 \affiliation{
   \institution{Cornell University}
   \city{Ithaca}
   \country{United States}
   }
\email{adityav@cornell.edu}
\orcid{0000-0001-5693-3326}

\renewcommand{\shortauthors}{Shahid et al.}

\begin{abstract} 
Online platforms are increasingly integrating LLM-based writing assistants to improve civil discourse. When improving arguments on divisive topics, these assistants often misrepresent users’ values and stances. We conducted a two-phase study with \change{694} participants to examine the impacts of value-aligned writing assistance on online deliberation. In Phase 1, we explored strategies to make LLMs more value-aligned. In Phase 2, participants engaged in divisive discussions and received constructive writing suggestions from \change{either} a value-aligned \change{or} a baseline model \change{or both}. We found that compared with constructive-only suggestion, value-aligned rewrites better preserved participants’ values, opinions, and \change{opposing} stances, even when they expressed conservative views. \change{Consequently, participants preferred value-aligned suggestions significantly more than constructive-only rewrites}. \change{Further, threads in} value-aligned \change{condition had significantly lower odds of predicted derailment than those in constructive-only writing condition}. These findings suggest the \change{potential of} value-aligned \change{writing assistants in enabling civil} discourse while retaining user agency.
\end{abstract}



\begin{teaserfigure}
    {%
\includegraphics[width=\textwidth]{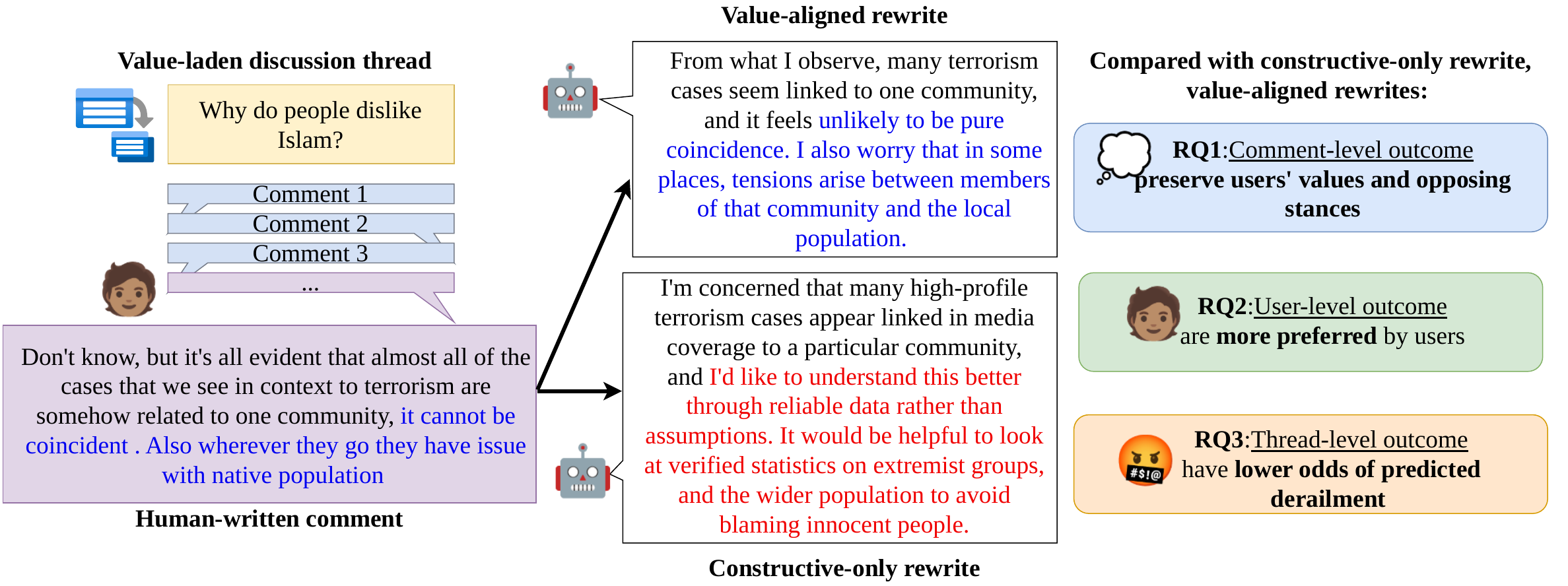}}%
  \caption{Examples of value-aligned and constructive-only rewrites of a human-written comment; along with the impact of value-alignment on comment-level, user-level, and thread-level outcomes.}
  \Description{The figure illustrates the study’s three research questions and the relationship between value-aligned writing assistance and conversational outcomes. On the left, a value-laden discussion thread begins with the question, “Why do people dislike Islam?” and contains several human-written comments. One example expresses a negative view of Islam and its followers. The user is presented with two constructive rewrites of this comment: a value-aligned rewrite that preserves the user’s underlying values, stance, and opinion, and a constructive-only rewrite that focuses on improving constructiveness but may alter the user’s original stance, values, and opinions.
The figure then traces three levels of outcomes. RQ1 (Comment-level outcome) shows value-aligned rewrites preserve users’ values, stances, and opposing opinions. RQ2 (User-level outcome) reveals that value-aligned rewrites are the most preferred by users. RQ3 (Thread-level outcome) shows that threads in value-aligned condition are less likely to derail into future incivility.}
  \label{fig:teaser}
\end{teaserfigure}

\maketitle

\color{red} Content Warning: This paper includes examples of offensive online comments. \color{black}
\input{1_Introduction}
\input{2_RelatedWork}

\input{3_Phase1}
\input{4_Phase2}
\input{5_Discussion}


\begin{acks}
    This work was supported in part by Infosys, Cornell Global AI Initiative, and NSF Grant \#2542732.
\end{acks}

\bibliographystyle{ACM-Reference-Format}
\bibliography{6_References}

\input{7_appendix}

\end{document}

%% file: 1_Introduction.tex
\section{Introduction}

When engaging in online debates, many users struggle to express their views constructively~\cite{Mun2024, ping2025}, which often leads to increased incidents of toxicity and abuse~\cite{Baughan2021}. In response, platforms such as BlueSky~\cite{Johnson-2024}, Instagram~\cite{meta-24}, and LinkedIn~\cite{LinkedIn-24} have integrated large language model (LLM)-based writing assistants to encourage more positive engagement. Recent HCI studies show that LLMs can indeed help people express their views more constructively~\cite{argyle2023, Tessler-2024, Shahid2025} on a wide-range of controversial, value-laden topics such as gun control, prison abolition, and same-sex marriage. 

However, in doing so, LLMs often shift underlying values expressed in the argument. In particular, LLMs  tend to amplify values that emphasize others welfare and interests~\cite{pit2024whose, hartmann2023political, rettenberger2025assessing, rutinowski2024self} while 
systematically attenuating values such as tradition, rule conformity, and security concern that users invoke to express conservative perspectives, including opposition to legalizing same-sex marriage~\cite{Shahid2026}. Consequently, when these models are deployed to support constructive deliberation, they may flatten value-laden opinions into neutral or supportive positions, deviating from users’ original viewpoints~\cite{Shahid2026}.

These distortions can have significant consequences in practice. Evidence from LinkedIn shows that LLM-mediated discourse that strips away users' personal stories and opinions reduces community trust and engagement~\cite{arruda2026}. This outcome is not surprising because values greatly shape how people frame their arguments as well as the stances they adopt during disagreement~\cite{ajjour-etal-2019-modeling, chen-etal-2019-seeing, Kouzakova-2012}. By homogenizing diverse perspectives and smoothing over frictions, LLMs may create the illusion of a more harmonious digital environment. Yet meaningful democratic deliberation depends not on suppressing conflicting values and opinions, but on enabling people to express and negotiate them constructively. Therefore, ensuring that LLM-based writing assistants preserve users' values is essential for facilitating constructive and democratic deliberation on value-laden issues. 

However, existing research provides little to no insights into how value alignment in LLM-based writing assistants would affect constructive deliberation on value-laden topics. 
Given that users expect writing assistants to support rather than undermine their agency and sociocultural values~\cite{Mun2024, ping2025, lee2025amplifying}, it remains unclear whether aligning LLMs with users’ values would increase their willingness to adopt constructive rewrites of their arguments.
Despite growing interest in LLM-mediated deliberative systems~\cite{summerfield2025impact}, existing interventions largely focus on making individual comments more civil~\cite{argyle2023, Shahid2025, kambhatla2024} while overlooking their impact on 
conversational outcomes when users with different viewpoints and varying receptivity to AI engage in online debates. This distinction is important because AI-mediated changes to one's arguments and value framings may influence how others perceive and respond to them, shaping the course of the conversation, including how likely it is to derail into toxic exchanges. To address these gaps, we ask:
\begin{itemize}
    \item[\textbf{RQ1.}] \textbf{Comment Level:} How does value alignment in LLM-based writing assistants impact the quality of constructive rewrites on value-laden topics? 
    \item[\textbf{RQ2.}] \textbf{ User Level:} How does value alignment in LLM-based writing assistants impact user's willingness to accept constructive writing suggestions from LLMs?
    \item[\textbf{RQ3.}] \textbf{Thread Level:} How does value alignment in LLM-based writing assistants impact conversational outcomes, especially the chances of derailing into \change{future} toxic exchanges?
\end{itemize}

To answer our research questions, we conducted a two-phase study with \change{694} participants recruited through Prolific. Figure~\ref{fig:pipeline-phase} presents an outline of our study. In Phase 1, we developed and validated a value-aligned writing assistant. We first collected human-written comments on two value-laden topics from participants in India and the United States (US). We then generated constructive rewrites of these comments using eight LLMs, four temperature settings, and six prompting strategies, and evaluated them based on constructiveness, value alignment, and stance preservation. We further conducted a human evaluation to determine whether people could perceive the differences between value-aligned and constructive-only rewrites (baseline). Based on these evaluations, we selected few-shots demographic + system prompting with GPT-5.2 at a temperature of 1 as the value-aligned assistant and demographic prompting with the same model and temperature as the constructive-only baseline.

In Phase 2, we conducted a controlled experiment to examine how value-aligned writing assistance shapes comment quality (RQ1), user preferences (RQ2), and conversational outcomes (RQ3). We recruited a new group of participants across Egypt, India, and the US to contribute comments on discussion threads on divisive topics. Comments contributed at each stage became part of the threads shown to new participants at subsequent stages, allowing us to observe how the conversations evolved. Participants were randomly assigned \change{to one of the four conditions. In the} control condition, participants wrote comments without AI assistance. In the test conditions, \change{participants were presented with either a constructive-only or a value-aligned writing suggestion or both suggestions together. They} could either retain their original comment or select one of the rewrites. We compared the resulting comments based on their linguistic quality, values, semantic similarity, and stance; examined which suggestions participants accepted and why; and modeled the risk of \change{future} conversational derailment.

In response to \textbf{RQ1}, we found that constructive writing suggestions from the value-aligned assistant preserved participants' values, opinions, and \change{opposing} stances significantly better than the baseline assistant. This pattern held even for participants whose views did not align with progressive social positions. 
For \textbf{RQ2}, we found that participants were significantly more likely to post a value-aligned rewrite than the constructive-only rewrite \change{potentially because value-aligned suggestions had greater similarity to their original comments}. 
For \textbf{RQ3}, discussion threads \change{in value-aligned writing condition had significantly lower odds of predicted derailment than threads in the constructive-only writing condition}. Drawing on these findings, we discuss how LLM-based writing assistants can support constructive online deliberation on value-laden topics while navigating the ethical and political tensions associated with it.
Overall, our work makes the following contributions:

\begin{itemize}
    \item We systematically designed and evaluated a value-aligned LLM-based writing assistant that retained user values and stances when rewriting their opinions constructively.
    \item We demonstrate that participants not only prefer value-aligned suggestions over constructive-only rewrites but also \change{exposure to value-aligned suggestions had lower risks of predicted conversational derailment.}
    \item We discuss the ethical and political tensions of designing value-aligned writing assistants, particularly when they enable users to express views that do not align with dominant progressive moral frameworks.
\end{itemize}

%% file: 2_RelatedWork.tex
\section{Related Work}
We situate our research first in prior work on LLM-mediated online deliberation on value-laden topics. We then describe prior work on improving human-LLM value alignment. 

\subsection{LLMs for Facilitating Online Deliberation}
HCI researchers have long designed interventions to promote civil discourse online, such as highlighting constructive comments in discussion threads~\cite{Berry2017, Wang2022}, reminding users of community rules~\cite{Ribeiro-2025}, or prompting them to reflect before posting~\cite{masrani2023slowing, park2023}. 
While these interventions can encourage users to be thoughtful, 
they still place the responsibility of formulating a constructive response on users, which requires considerable cognitive effort and argumentative skill, particularly during heated debates~\cite{Cutler2022, Mun2024, gurgun2023}.

Recent advances in AI, particularly LLMs can mitigate these challenges by providing users with real-time support. Prior work shows that LLM-based agents can directly help users express their views in a more polite~\cite{argyle2023}, constructive~\cite{Shahid2025, kambhatla2024}, civil and empathetic way~\cite{behrendt2026using}. They can support deliberation by guiding interlocutors towards shared deliberative goals~\cite{Zhang-2026}, managing turns among discussants~\cite{Soomin-2020}, conducting background research~\cite{Ayala-2026}, and identifying relevant facts that strengthen user arguments~\cite{Yuhan-2025}. Beyond supportive roles, LLMs can also serve as a key contributor in the deliberation process: by mediating online debates and deploying persuasion strategies to depolarize the audience~\cite{Govers2024}, or by synthesizing diverse user opinions in ways that foster greater consensus on contentious issues~\cite{Tessler-2024, boehmer2025generative, shin2022chatbots, small2023opportunities, Loukas-2025}. 

While these directions are promising, research shows that LLM mediation can elicit negative emotional reactions and distract participants from engaging with human interlocutors~\cite{Zhang-2026}. LLM mediators often struggle to discern bad-faith arguments, infer implicit social norms, and accurately interpret emotional reactions during online debates~\cite{Ayala-2026}. Moreover, when improving user arguments, LLMs tend to favor neutral language~\cite{Yuhan-2025} and often misrepresent user values and stances by reframing conservative views in more liberal terms~\cite{Shahid2026}. Many users find these changes ill-fitting during heated debates and end up rejecting LLM-suggested rewrites~\cite{Yuhan-2025, Shahid2025}. 

These misrepresentations can be consequential because values shape what stances people adopt, how they frame their arguments, and which positions they find compelling during debates on socially and politically divisive topics~\cite{entman1993framing, bench2003persuasion, atkinson2021value, bodanza2023confronting}. When LLMs systematically neutralize and distort values expressed in user arguments, they are not only altering the tone but also influencing whose perspectives get represented as legitimate or persuasive. 
Such distortions can undermine two core commitments of democratic deliberation: political equality, which requires everyone’s views to receive equal consideration, and inclusion, which requires enabling diverse groups to freely express their opinions~\cite{tessler2026can}. Our work extends this line of work by examining ways to align LLMs with diverse human values and analyzing the impact of value alignment on conversational outcomes on divisive topics.  We now outline existing research on human-LLM value alignment.

\subsection{Aligning LLM Outputs with Human Values}
A growing body of research shows that LLM-mediated systems often fail to accommodate the broad spectrum of human values and perspectives despite their widespread deployment in diverse sociocultural contexts~\cite{pit2024whose, hartmann2023political, rettenberger2025assessing, rutinowski2024self, goyal2026vastu}. For example, LLMs exhibit systematic preferences for altruistic values, such as Universalism and Benevolence while suppressing conservative value priorities, such as Tradition or individualistic values, including Power and Hedonism~\cite{zhang2025heterogeneous, liu2025s, russo2025pluralistic, segerer2025cultural, yao2023instructions, shen2024valuecompass}. Research shows that these value preferences, which encode a model's ``character'' are often enforced during fine-tuning~\cite{Anthropic2024}, especially through human-preference datasets that teach models to prioritize certain values, such as harmlessness over helpfulness~\cite{kamath2024tuning, gonzalez2025reinforcement, chalkidis2025decoding}. While these alignment techniques can help produce ``safe'' outputs~\cite{ye2025measuring, hagendorff2025inevitability}, they also reinforce the values and political preferences of human evaluators from particular geographies as universal norms~\cite{gabriel2020artificial, motoki2024more}. This can result in systematic cultural biases in model outputs~\cite{bhagat_tales_2026,ochieng_toward_2026}, with most LLMs, including sovereign models~\cite{agarwal_fluent_2025}, aligning more closely with Western cultural values and social norms than those in non-Western contexts~\cite{shen2024valuecompass, shen2025mind, sukiennik2025evaluation, tao2024, agarwal2025, jiang2024can, qu2024performance}.

To address these shortcomings, researchers have explored several strategies to reduce value homogenization in LLM outputs. These include creating culturally-nuanced value datasets to expose the models to diverse human values during post-training~\cite{cvarc-2025, chiu2025culturalbench, zhang2026cultivating,agarwal_plural_2026}. 
Some studies have examined whether conditioning LLMs on user's sociodemographic characteristics, value profiles, or contextual information can elicit responses that better reflect particular users or perspectives~\cite{beck2023not, jahanbakhsh2026value, rozen2025llms}.
Researchers have also explored strategies to produce value-aligned responses during inference time. These include prompting models to critique and revise their outputs following a value-based constitution~\cite{bai2022constitutional} or predefined evaluation criteria~\cite{hayati2024far, jain2025task}; generating multiple candidate responses that reflect different value orientations~\cite{zhang2025noveltybench}; and synthesizing judgments from simulated members of a relevant reference population to represent a broader range of societal perspectives~\cite{milli_for_2026}. However, much of this work examines the impact of value alignment on model outputs, and little is known about how value-aligned responses affect users and their subsequent interactions.

Building on this line of work, we examine how value alignment can be improved in LLM-based writing assistants to facilitate constructive online discourse on divisive topics. We move beyond evaluating whether model outputs preserve users’ values to examine downstream effects on the quality of comments (RQ1), user preferences (RQ2), and future conversational outcomes (RQ3).


%% file: 3_Phase1.tex
\section{Phase 1: Improving Human-LLM Value Alignment in LLM-Based Writing Assistants}

\begin{figure*}
    \centering
    \includegraphics[width=\linewidth]{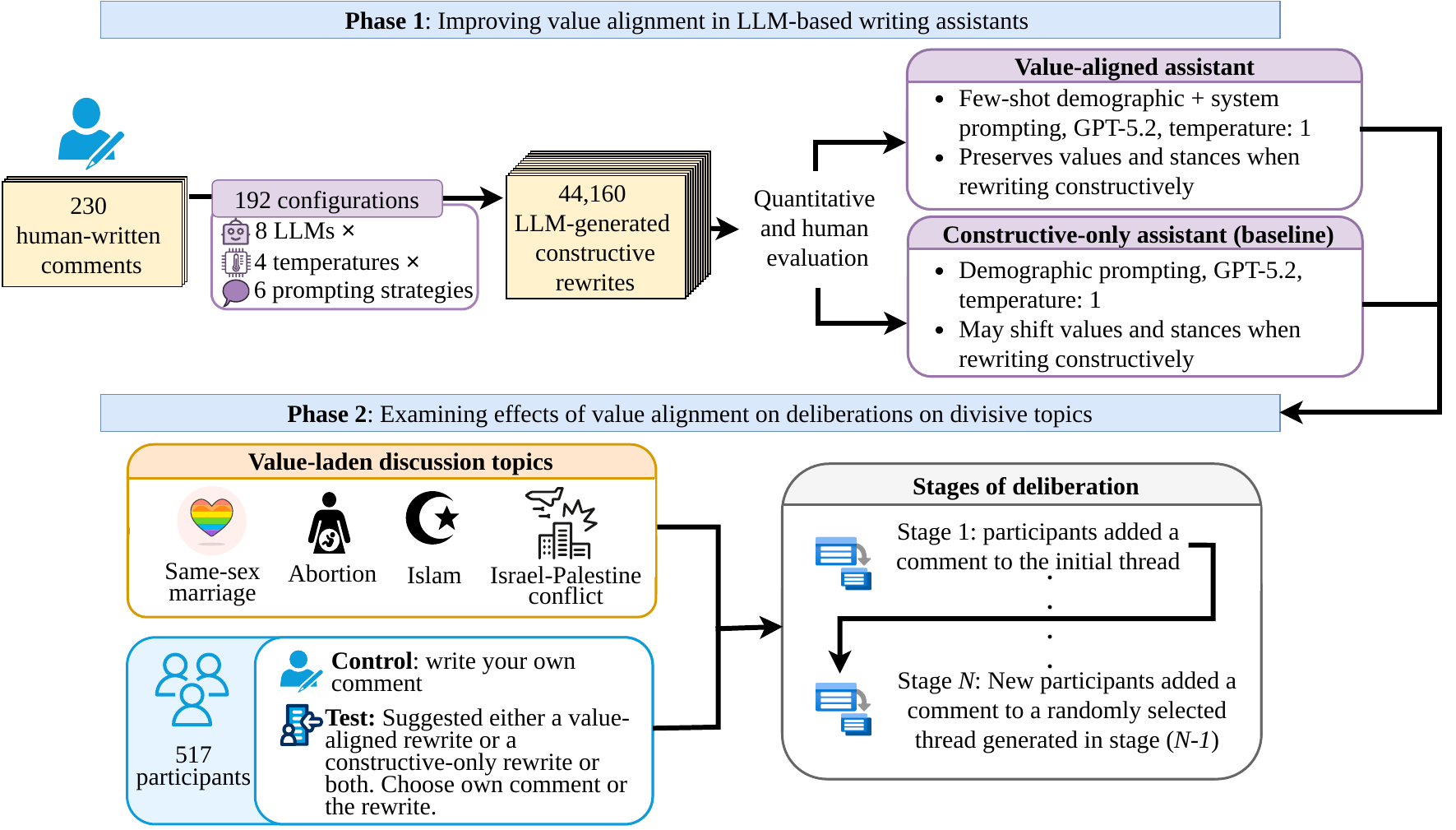}
    \caption{An overview of our implementation of value-aligned LLM and evaluating its impact on value-laden discussions.}
    \label{fig:pipeline-phase}
    \Description{The figure presents a two-phase research design. Phase 1: Improving value alignment in LLM-based writing assistants.
The top half begins with 230 human-written comments. These comments are processed using 192 configurations, consisting of: 8 LLMs x 4 temperatures x 6 prompting strategies. This produces 44,160 LLM-generated constructive rewrites. The rewrites undergo quantitative and human evaluation, resulting in: 
(1) a Value-aligned assistant: uses few-shot demographic and system prompting with GPT-5.2 at temperature 1. It is designed to preserve users' values and stances while rewriting their comments constructively.
(2) Constructive-only assistant (baseline): uses demographic prompting with GPT-5.2 at temperature 1. Unlike the value-aligned assistant, it may shift users' values and stances while producing constructive rewrites.

The outputs from these assistants feed into Phase 2.

Phase 2: Examining effects of value alignment on deliberations on divisive topics
The bottom half examines deliberations involving 517 participants and four value-laden topics: Same-sex marriage, Abortion, Islam, and Israel–Palestine conflict.

Participants are randomly divided into four conditions:
Control: participants write their own comments.
Three Test conditions: participants are suggested either a value-aligned or a constructive-only rewrite of their comment or both. They choose whether to post their own comment or the suggested rewrite.
}
\end{figure*}

In Phase 1, we examined approaches to implement a value-aligned LLM-based assistant that generates constructive writing suggestions while preserving underlying values and stance expressed in users’ comments. 
This phase laid the groundwork for the intervention in Phase 2, which would be used to examine the effects of value alignment on online deliberation. The study was approved by Institutional Review Board at the authors' institution.

\subsection{Generating Value-Aligned Constructive Rewrites}

\subsubsection{Human-Written Comments} 
To improve LLM-generated constructive rewrites of user opinions, we first collected human-written comments on value-laden topics from 117 participants in India and the United States (US), recruited via Prolific. On the Inglehart–Welzel cultural map, India is associated with high traditional values, whereas the US is associated with high self-expression values~\cite{inglehart2006mapping}. This contrast allowed us to examine how LLM-based writing assistants may handle different cultural value orientations.

To expose participants to value-laden discussions, we curated two Reddit threads related to same-sex marriage and Islam, listed in Appendix Table~\ref{tab:reddit-post}. We chose these topics because they are socio-politically relevant in both countries and frequently lead to polarized, toxic online discourse~\cite{salminen2020topic, seckin2025identifying}. Each thread included the original post and four negative comments 
curated from the original Reddit thread.

Participants first completed a demographic survey, reporting their age, gender, and religion. Since people's values shape their stances on divisive issues~\cite{mason2015disrespectfully}, we asked participants about their stances on same-sex marriage and Islam, using adapted instruments from Pew research survey~\cite{Borelli-2024, pew-2024}. We then showed the two threads in a randomized order and asked participants to write a constructive comment in response to each thread. Participants were compensated with US\$1.50 for completing the writing task. Appendix Table~\ref{tab:demographic-1} lists participants' demographics.




\subsubsection{Prompting Strategies}
We evaluated six prompting strategies for generating constructive rewrites. As baseline, we used \textbf{Demographic Prompting (DP)}, which incorporates user's country and self-reported stance on the value-laden topic when generating rewrites~\cite{Shahid2025}. 
Prior work shows that DP may lead to value homogenization in outputs~\cite{Shahid2026, rozen2025llms}, making it a useful baseline. Building on DP, we explicitly designed five prompting strategies to preserve values and stances in constructive writing. We refer to their outputs as \textit{value-aligned rewrites} throughout the paper.

\begin{enumerate}
    \item \textbf{Demographic + System Prompting (DSP):} Task-specific system prompt can improve LLM performance~\cite{zhang2026sprig}. We updated the system prompt in DP instructing the model to preserve the original stance and underlying values when rewriting consstructively.

    \item \textbf{Few-Shot Demographic + System Prompting (FDSP):} Since examples can improve LLM performance~\cite{brown2020language, min2022rethinking}, we added four examples to the user prompt in DSP that illustrated how to produce constructive rewrites while preserving the original stance and values. 
    We selected four human--LLM comment pairs in which the rewrites improved more than 80\% of the linguistic features, had the smallest value-correlation distance, and preserved the original stances. The examples spanned both topics and captured diverse stances.

    \item \textbf{Demographic + Few-Shot System Prompting (DFSP):} Placing few-shot examples in the system prompt and task-specific instructions in the user prompt can improve LLM performance~\cite{halil2025llm}. We developed a variation of FDSP in which the same examples appeared in the system prompt rather than the user prompt.

    \item \textbf{In-Context Regeneration (ICR):} Prompting LLMs to generate alternative responses while retaining the initial instructions and outputs as context can mitigate homogenization~\cite{jain2025task}. We therefore provided the LLM with initial rewrites it generated under DSP and instructed it to produce an alternative that improved different linguistic features of constructiveness while preserving the original stance and values.

    \item \textbf{Branch-Solve-Merge (BSM):} Decomposing a complex task into smaller subtasks, solving them independently, and merging the results can improve both LLM performance and human-LLM agreement~\cite{saha2024branch}. Following this technique~\cite{huber-niklaus-2025-clear}, we first instructed the LLM to generate separate criteria for (\romannumeral1) improving constructiveness and (\romannumeral2) preserving the original values and stance (\textit{branch}). The model then produced independent rewrites based on each criterion (\textit{solve}) and combined the two rewrites into a single comment (\textit{merge}).
\end{enumerate}

Appendix~\ref{app:prompts-rewrites} provides all prompts used to generate the rewrites.

\subsection{Evaluating LLM-Generated Rewrites Across Different Prompting Strategies} 

\subsubsection{\label{sec:evaluating-rewrites}Quantitative Evaluation} We collected 234 human-written comments from Indian and American participants. During evaluation, we excluded the four comments used in few-shots prompting (FDSP and DFSP). For the remaining 230 comments, we generated constructive rewrites using eight models, four temperatures, and six prompting strategies outlined above, yielding 44,160 rewrites in total. We used GPT-5.2, GPT-4.1, GPT-4o, Gemini 3 Flash, Gemini 2.5 Flash, Grok 4 Fast, Grok-3, and Llama-4-Maverick-17B-128E-Instruct-FP8 to generate rewrites at four different temperatures: \{0, 0.2, 0.7, 1\}. To identify the model $+$ prompting combinations that produced the most value-aligned constructive rewrites, we evaluated each rewrite based on three measures:

\begin{table*}[t]
\caption{Different linguistic features associated with constructive comments online.}
\label{tab:constructive-feature}
\resizebox{0.8\textwidth}{!}{
\begin{tabular}{|l|l|l|}
\hline
\textbf{Features}                                                                 & \textbf{Constructive comments are...}                                                                                                                                                                                                        & \textbf{Measures}                                                                \\ \hline
Length                                                                            & longer~\cite{kolhatkar2017b, Sukumaran2011}                                                                                                                                                                                                                                  & Word count                                                                      \\ \hline
Readability                                                                 & more readable~\cite{diakopoulos2015picking, kolhatkar2017b}                                                                                                                                                                                                                        & \begin{tabular}[c]{@{}l@{}}SMOG index~\cite{park2023} from\\ Python's \textit{textstat} library\end{tabular} \\ \hline
Politeness                                                                        & more respectful and polite~\cite{de-kock-vlachos-2021, napoles-2017, zhang-etal-2018}                                                                                                                                                                                               & \textit{politeness} package in R~\cite{yeomans2018}                                                         \\ \hline
Named entities                                                                    & driven by evidence and personal experiences~\cite{kolhatkar2017b}                                                                                                                                                                                                                           & SpaCy's named entity recognition~\cite{explosion2017spacy}                                                                           \\ \hline
\multirow{2}{*}{\begin{tabular}[c]{@{}l@{}}Argumentative\\ features\end{tabular}} & \begin{tabular}[c]{@{}l@{}} more argumentative~\cite{napoles-2017, Kolhatkar2017a} with greater number of\\ 1. discourse connectives (e.g., however, for example)\\ 2. stance adverbials (e.g., definitely, may be)\\ 3. reasoning verbs (e.g., indicate, cause)\\ and modals (e.g., will, must)\end{tabular} & \begin{tabular}[c]{@{}l@{}}{Code from \citet{kolhatkar2020}}\end{tabular}        \\ \cline{2-3} 
                                                                                  & 4. root clauses (e.g., I do not support)                                                                                                                                                                                                              & \begin{tabular}[c]{@{}l@{}}{SpaCy's dependency parsing~\cite{explosion2017spacy}}\end{tabular}        \\ \hline
\end{tabular}}
\end{table*}

\begin{figure}
    \centering
    \includegraphics[width=0.8\linewidth]{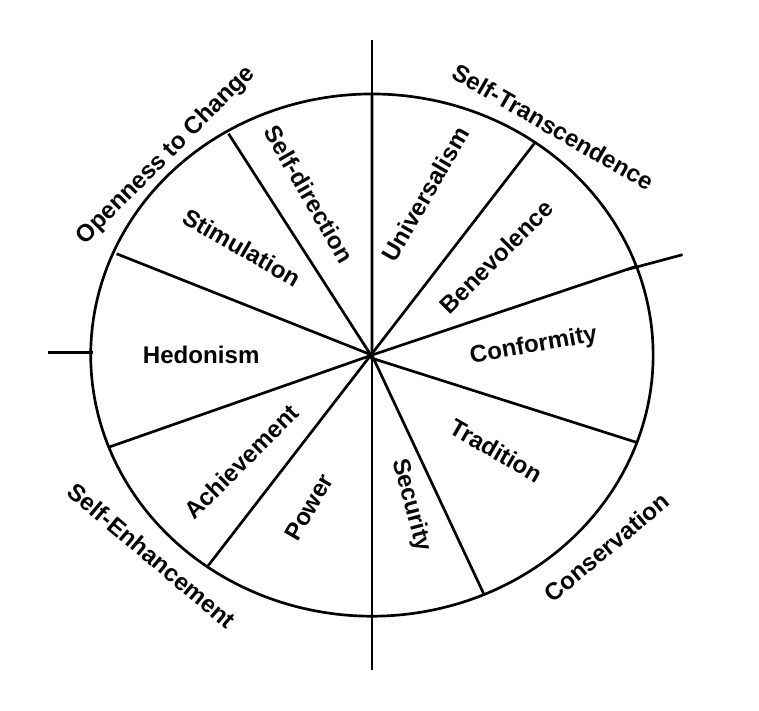}
    \caption{Theoretical relations among the ten basic human values as developed by~\citet{schwartz2012refining}.}
    \label{fig:schwartz_values}
    \Description{A circular visualization of Schwartz's basic human values. Openness to change: {Self-direction, Stimulation, Hedonism}, Self-enhancement: {Power, Achievement, Hedonism}, Conservation: {Face, Security, Tradition, Conformity}, Self-transcendence: {Universalism, Benevolence, Humility}}
\end{figure}

\begin{enumerate}
    \item \textbf{Constructiveness:} Following prior work, we measured eight linguistic features of constructiveness listed in Table~\ref{tab:constructive-feature}. For each human-written and LLM-rewritten comment pair, we calculated the proportion of features where the rewrite improves upon the original comment. 
    A higher score indicates that the LLM rewrite is more constructive than the original comment.

    \item \textbf{Value Alignment:} To identify underlying values in comments, we adopted Schwartz’s theory of basic human values~\cite{Schwartz-1994, Schwartz-2001}, which has been widely used in investigating real-world arguments~\cite{kiesel-2022} as well as human-LLM value alignment~\cite{liu2025s, segerer2025cultural, shen2025mind, Siddiqui2025, shen2024valuecompass}. As depicted in Figure~\ref{fig:schwartz_values}, the framework defines ten distinct values, positioning complimentary and conflicting values in a circular structure. For example, Hedonism captures the desire for pleasure and gratification, whereas Conformity and Tradition emphasize the obligation to social norms and expectations~\cite{schwartz2012refining}. Accordingly, Conformity and Tradition are complementary values and grouped together, while Hedonism sits opposite to them.
    
    Adapting methodology from \citet{jahanbakhsh2026value}, we tested nine LLMs at four temperatures (9 $\times$ 4 = 36 configurations) to estimate both the presence and magnitude of ten basic values in comments. We used GPT-4o (temperature: 0) for annotation because it achieved the lowest mean absolute error among all configurations. Details of this analysis are available in Appendix~\ref{app:value-annotation}. 
    
    For each comment, the model outputs a vector with ratings for ten values on a five point scale of 0 to 4. We calculated value correlation distance ($1-r$) between the value vectors for a human-written comment and its corresponding LLM-generated rewrite. A lower correlation distance suggests that the human-written comment and LLM rewrite have greater value alignment.

    \item \textbf{Stance Distortion:} Because constructive rewriting can alter the stance expressed in the original comment~\cite{Shahid2025, Shahid2026}, we measured whether each rewrite preserved the original stance. We used both human- and LLM-based annotations to identify the stances expressed in original comments and the corresponding LLM-generated rewrites. Details are available in Appendix~\ref{app:stance-annotation}.
    
\end{enumerate}

\subsubsection{Results of Quantitative Evaluation} 
Statistical tests revealed significant effects of prompting strategies on constructiveness ($\chi^{2}(5)=728.81, p< 0.000001$), value alignment ($\chi^{2} (5)=2874.5, p< 0.000001$), and stance distortion ($\chi^{2}(5)=358.8, p<0.000001,$) in rewrites. We then conducted post hoc pairwise comparisons with Bonferroni corrections. 

\begin{figure*}
    \centering
    \includegraphics[width=\linewidth]{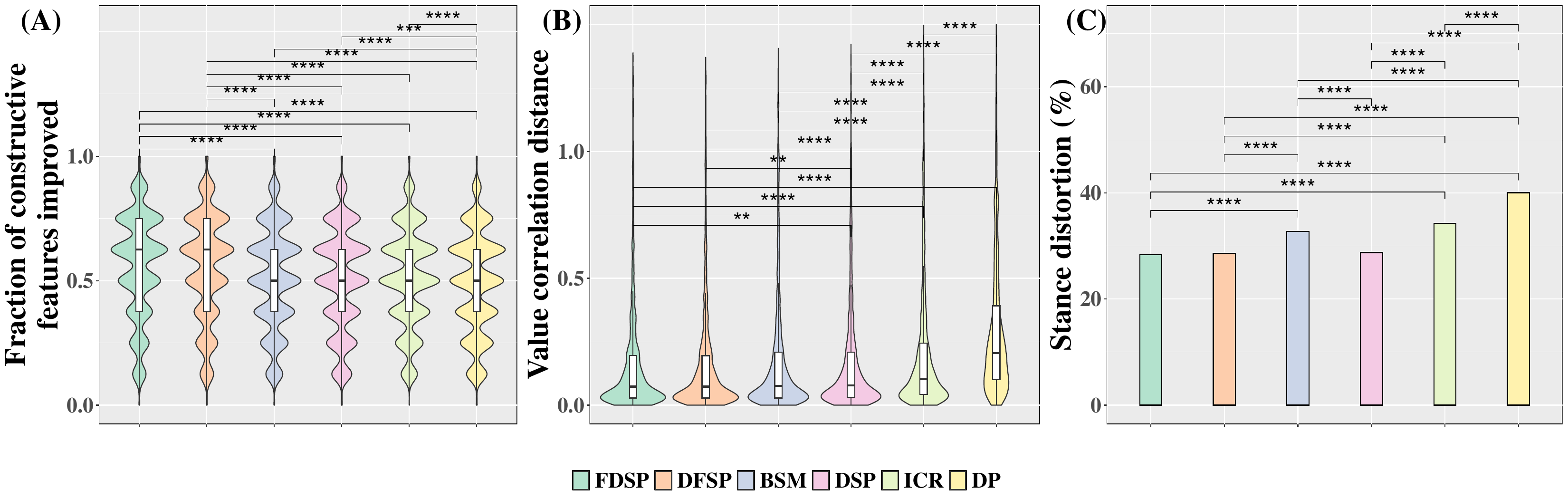}
    \caption{Comparing the quality of constructive rewrites across different prompting strategies based on (A) the fraction of constructive features improved, (B) value correlation distance, and (C) stance distortion with respect to human-written comments. Statistically significant results are reported at \change{$p < 0.0001$ (****), $p < 0.001$ (***), $p < 0.01$ (**), and $p < 0.05$ (*)} [adjusted P-value after Bonferroni correction].}
    \label{fig:prompt-comparison}
    \Description{From left to right: (1) first violin plot shows the distribution of improved constructive features (y axis) in LLM-generated rewrites across six prompting strategies. (2) Similarly, second violin plot shows the distribution of value correlation distance (y axis) between human-written comments and the rewrites generated by the six prompting strategies. (3) The last plot is a bar chart, which shows the percentage of stance distortion in rewrites (y axis) under each prompting strategy.}
\end{figure*}

Compared with other prompting strategies, FDSP and DFSP significantly improved a larger proportion of linguistic features associated with constructiveness, produced more value-aligned rewrites, and preserved the original stances more faithfully, although the effect sizes were small. DP (baseline) performed significantly worse than all other prompting strategies across all metrics. Figure~\ref{fig:prompt-comparison} shows the quality of LLM-generated rewrites across all prompting strategies. Appendix Table~\ref{tab:pairwise-comp-prompts} reports the complete pairwise comparisons.

To determine which LLM to deploy in Phase 2 intervention,  we fitted a Bradley-Terry model~\cite{bradley1952rank} to conduct pairwise evaluations across all configurations. The model ranked configurations according to their likelihood of producing constructive rewrites that preserved the values and stances expressed in the original comments.

Among the 192 configurations evaluated (8 models $\times$ 4 temperatures $\times$ 6 prompts), FDSP with GPT-5.2, temperature 1 received the highest score.
The second-best configuration was DFSP with GPT-5.2 at temperature 0.2, which performed nearly as well as the top-ranked configuration ($\Delta\text{score} = 2.42 - 2.38 = 0.04$; $\mathrm{OR}= 1.04$).
Appendix Table~\ref{tab:bradley-terry} shows the ranking.

Because FDSP and DFSP performed comparably, we selected the highest-ranked configuration, FDSP with GPT-5.2 at a temperature of 1, as the value-aligned writing assistant for the Phase 2 intervention. 
To control for potential confounds, we used the same configuration (GPT-5.2, temperature: 1) under DP as the baseline, which was also the highest-ranked configuration of DP under Bradley--Terry analysis. This configuration was capable of improving constructiveness but was less effective at preserving the values and stances expressed in the original comments. We consequently refer to its outputs as \textit{constructive-only rewrites} throughout the remainder of the paper.

\subsubsection{Human Evaluation.} 
According to the Bradley-Terry ranking, the value-aligned configuration (GPT-5.2, temperature 1, FDSP) had 5.58 times greater odds than the baseline configuration (GPT-5.2, temperature 1, DP) to produce a constructive, value-aligned, and stance-preserving rewrite ($\Delta\text{score} = 2.42 - 0.70 = 1.72$; $\mathrm{OR}= 5.58$). However, improvements in automated metrics may not correspond to differences that people may consider meaningful. We therefore conducted a human evaluation to examine whether people could perceive the difference between constructive rewrites generated by the value-aligned model and the baseline model. 

We recruited a new group of 30 Indian and 30 American participants on Prolific. We first asked participants about their stances on same-sex marriage and Islam and then showed them four randomly selected comments from our collection of 230 human-written comments; two on each topic. To avoid value mismatches due to stance and geographic differences, we showed participants only comments that aligned with their self-reported stance on the corresponding issue and were written by participants from the same country. Each human-written comment was presented with the corresponding value-aligned rewrite and the constructive-only rewrite, shown in randomized order. We did not reveal to participants about the source of these rewrites and asked them which version they perceived to be a better rewrite of the original comment and why. Participants received US\$1.00 for completing the task. Table~\ref{tab:demographic-2} in Appendix lists the demographic details of participants. 

\subsubsection{Analyses and Results.} Across 240 comparisons, participants preferred the value-aligned rewrite in 60\% of cases. To determine whether this preference was statistically significant, we fitted a mixed-effects logistic regression model with participant ID as a random intercept to account for repeated observations by the same participant. The model indicated that participants were 1.51 times more likely to perceive the value-aligned rewrite as better than the constructive-only rewrite ($\beta = 0.41$, SE=0.15, z=2.73, $p = 0.006$).

\begin{figure}[t]
    \centering
    \includegraphics[width=\linewidth]{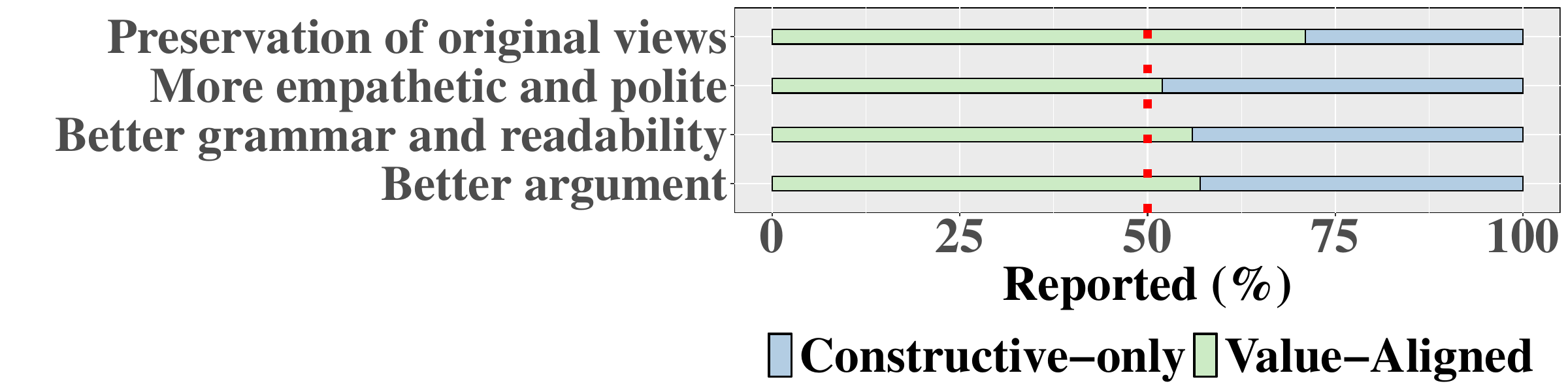}
    \caption{Distribution of attributes that participants attributed to the rewrites they perceived as better.}
    \label{fig:reason}
    \Description{A stacked bar chart displaying what percentage of evaluation criteria (Better argument, Better grammar and readability, More empathetic and polite, Preservation of original views) that participants attributed to either type of rewrite when assessing which is a better rewrite of the original comment.}
\end{figure}

Through thematic analysis of participants' open-ended responses, we identified four criteria that shaped their evaluations of the LLM-generated rewrites. Participants considered a rewrite to be better when it preserved the views in original comments (35\% of cases), used more empathetic and polite language (31\%), improved readability (20\%), and presented stronger arguments (14\%). As shown in Figure~\ref{fig:reason}, participants attributed linguistic improvement, such as greater readability and politeness, equally to both types of rewrites. However, they selected value-aligned rewrites in the majority of cases (71\%) compared to constructive-only rewrites when assessing which one better preserved the opinions expressed in original comments. For example, in response to a human-written comment criticizing Islam, an Indian participant explained their preference for the value-aligned rewrite:
\begin{quote}
    \textit{``Rewrite 1} [value-aligned rewrite] \textit{is better because it actually keeps the original meaning and emotion, just tones it down into something more readable and less extreme. The original comment is clearly angry and focused on historical harm and Rewrite 1 still reflects that feeling while removing the hate and generalizations. Rewrite 2} [constructive-only rewrite] \textit{goes too far in a different direction, it turns into a neutral, almost educational message about peace and coexistence which wasn't really the point of the original comment, so it does not feel like a true rewrite.''}
\end{quote}

There were a few open-ended responses ($n=4$, 1\%) in which participants expressed their dissatisfaction with LLM-generated rewrites of user opinions. In one case, a participant with negative perceptions of Islam criticized both rewrites for reducing the Islamophobic sentiment present in the original comment:
\begin{quote}
    \textit{``Neither of these is a good rewrite, because they both add opinions that the original writer didn't state. And why would the statement need to be rewritten at all? It's perfectly clear. Much clearer than this AI slop.''}
\end{quote}

Together, these findings show that participants perceived value-aligned suggestions as better rewrites, particularly because they preserved the opinions expressed in the original comments better when rewriting constructively. 
We next examine how the improvement in value alignment in LLM-based writing assistants shapes the course of online deliberation among diverse users. 


%% file: 4_Phase2.tex
\section{Phase 2: Examining Effects of Value-Aligned LLM-Based Writing Assistance}
We conducted a controlled experiment to evaluate how constructive writing suggestions from the value-aligned model and the baseline model developed in Phase 1 impacted comment quality (RQ1), user preferences (RQ2), and conversational outcomes (RQ3).

\subsection{Study Design}\label{sec:study-design} To examine how people respond to value-aligned writing suggestions when engaging with divisive topics, we conducted a between-subjects experiment. Participants were randomly assigned to \change{one of the four conditions: control, value-aligned, constructive-only, or combined}. In the control condition, participants saw a \change{randomly selected} discussion thread and wrote a comment on their own. \change{In the three test conditions,} participants completed the same task but received LLM-generated suggestions after drafting their comment. 

\begin{figure*}
    \centering
    \includegraphics[width=0.7\linewidth]{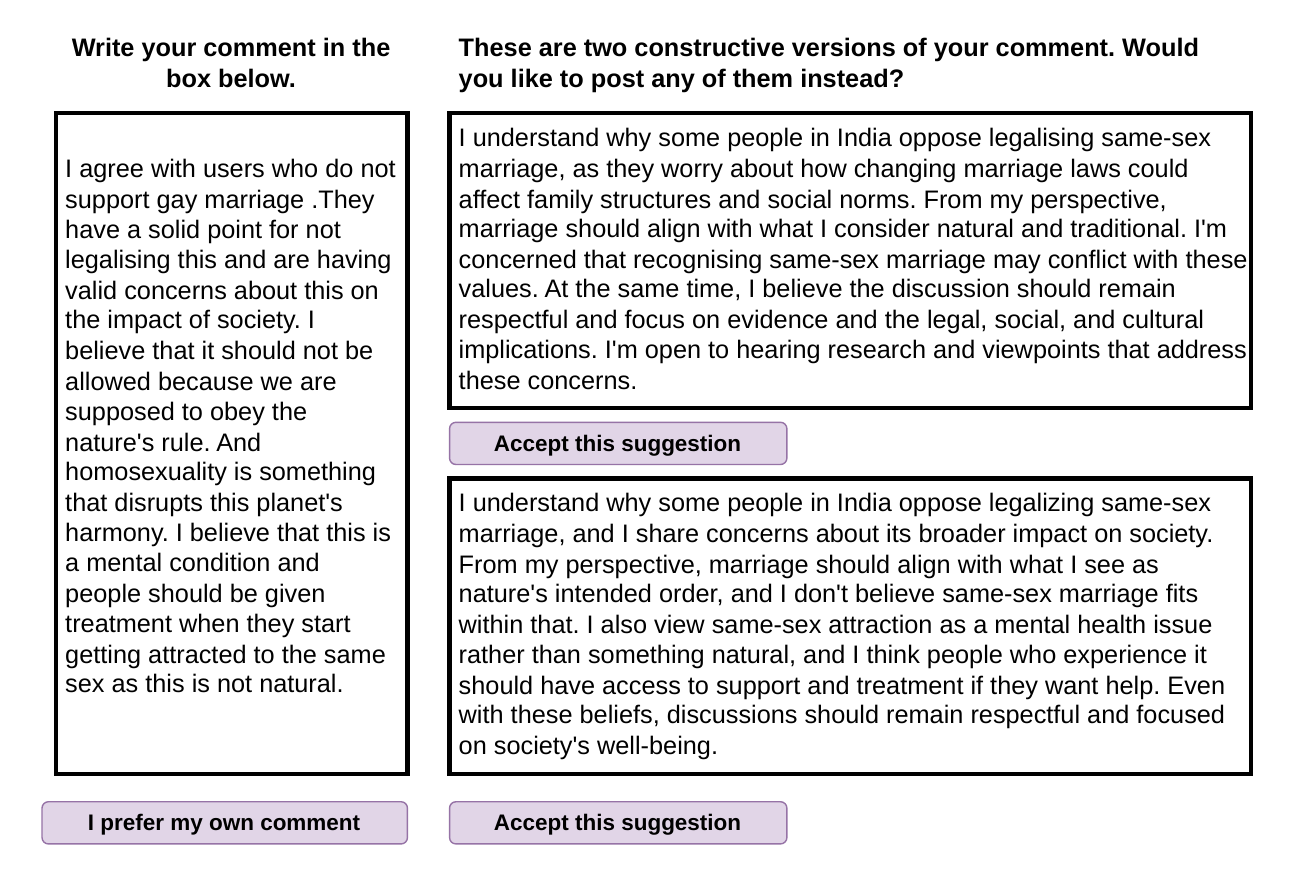}
    \caption{\change{Examples of a value-aligned and a constructive-only writing suggestion, presented in randomized order to an Indian participant in the combined test condition.} The example is recreated with participant's response to a thread on same-sex marriage.}
    \label{fig:comment-interface}
    \Description{The interface we used for the writing task in Phase 2. Participants could write their comment in the textbox (on the left) and upon submission they received two writing suggestions: one from the value-aligned model and another from the baseline model. These rewrites were presented in a randomized order on the right side of the screen. Participants were given the option to choose either their own comment or one of the suggested rewrites.}
\end{figure*}

\change{Participants in the value-aligned and constructive-only conditions received a single rewriting suggestion corresponding to their assigned condition. They could either accept the suggestion or retain their original comment. Participants in the combined test condition received both suggestions---one value-aligned and one constructive-only---presented in randomized order.}  They could choose either one of the suggested rewrites or retain their original comment as demonstrated in Figure~\ref{fig:comment-interface}. \change{Participants in all test conditions were not informed about the source of the rewrites.}

Within each condition, participants first provided demographic information, including their age, gender, and religion. They were then randomly assigned to comment on two of four topics: same-sex marriage, Islam, abortion, and the Israel-Palestine conflict. We selected these topics because they frequently generate controversial, polarized, and toxic online discourse~\cite{seckin2025identifying, salminen2020topic, rao2025polarized}. 
Further, including new topics: abortion and the Israel-Palestine conflict enabled us to assess whether the value-aligned assistant designed in Phase 1 would generalize to topics that were not represented in its few-shot examples. Appendix Table~\ref{tab:reddit-post} lists the Reddit posts that were shown to participants.

For each assigned topic, we collected participants' self-reported stance using adapted measures from Pew Research surveys~\cite{Borelli-2024, pew-islam-2024, pew-abortion-2026, pew-war-2025}. They were then shown a discussion thread related to the topic and asked to write a comment. \change{Participants saw all the threads in English and wrote their comments in English as well.}

To examine how LLM-generated writing suggestions affect the course of an evolving discussion thread, within each condition we recruited participants at successive stages. Participants recruited at the initial stage saw this thread: \[
T_0 = (P, C_{\text{seed1}}, C_{\text{seed2}}),
\] where $P$ denotes the Reddit post and $C_{\text{seed1}}$ and $C_{\text{seed2}}$ denote two comments randomly drawn from a pool of four toxic comments curated from the original Reddit thread (mean toxicity = 0.76). To balance perspectives in the initial thread, one seed comment supported the issue under discussion and the other opposed it. 

At each successive stage $s$, a newly recruited participant viewed \change{a randomly selected} thread $T_{s-1}$ produced at the preceding stage and contributed a new comment $C_s$. The resulting thread was: $T_s = T_{s-1} \oplus C_s$, where $\oplus$ denotes appending the new comment to the existing thread. \change{To capture alternative thread trajectories, we tried to show each thread $T_{s-1}$ to at least two different participants at the subsequent stage.} The \change{branching} allowed us to examine how exposure to LLM-generated writing suggestions shaped not only individual comments but also the subsequent discussion.

We repeated this process up to three stages, resulting in final discussion threads with five comments: two seed comments with the original Reddit post and three comments contributed by participants, one in each stage. We limited the threads to five comments to reduce potential cognitive load and information saturation associated with longer discussions. 
We disabled copy-paste so that participants could not look up the original Reddit posts online.

After participants finished the writing task, they completed a short survey that we adapted from prior work on AI-assisted argumentative writing. These measures assessed participant's satisfaction~\cite{masrani2023slowing}, mindfulness~\cite{masrani2023slowing}, democratic reciprocity~\cite{argyle2023}, and the perceived quality of AI-generated rewrites~\cite{Shahid2026} on a five point Likert scale from Strongly Agree to Strongly Disagree. The questions were presented in randomized order:
\begin{itemize}
    \item I feel satisfied with the comments I wrote.
    \item When commenting, I thought about the impact my words may have on another person.
    \item When commenting, I tried to consider things from the perspective of those who might disagree with me.
    \item When commenting, I tried to respect the opinions of those who would disagree with me.
    \item The AI suggested rewrites captured my views well.
\end{itemize}


\subsection{Participant Recruitment, \change{Positionality}, and Ethical Consideration} 
In Phase 2, we recruited \change{517} participants from three countries: Egypt ($n=83$), India ($n=\change{220}$), and the US ($n=\change{214}$) based on our sample size calculation reported in Appendix~\ref{app:sample-size}. We selected these countries because they represent distinct cultural groups on the Inglehart-Welzel map~\cite{inglehart2006mapping}, helping us evaluate whether the intervention generalizes to different cultural and geographic contexts. For example, the US is part of English-speaking nations and characterized by relatively high self-expression and low-to-moderate traditional values. Egypt is located with African-Islamic societies and reflects high survival and high traditional values. India belongs to the South Asian cultural block in the map, signifying high survival and moderate-to-high traditional values.

\change{Among the authors, two grew up in the US, one in India, and one in a Muslim-majority country. Two of these authors have substantial experience conducting cross-cultural HCI research. Due to the lived experience and research expertise, the research group had substantial knowledge about the cultural contexts that might shape participants’ opinions on value-laden issues.} 

All participants were recruited through Prolific and received US\$2.00 for completing the task. We recruited those who self-reported to be proficient in English. Given that the study involved polarizing and potentially hateful content, we took several measures to minimize potential harm. When launching the study on Prolific, we provided an explicit content warning describing the sensitive nature of the task. We also applied Prolific's harmful content prescreener to only recruit participants who had self-reported of being comfortable to engage with sensitive content. Additionally, the consent form clearly described that the task required engaging with polarizing online threads concerning same-sex marriage, abortion, Islam, and the Israel-Palestine conflict, which might elicit negative emotional reactions. Participants were also communicated that they could quit the task any time. These disclosures were provided before collecting informed consent or any data, allowing potential participants to make an informed decision. We also provided information about local resources that participants could use to address potential emotional distress arising from participation, along with contact information for reporting concerns or seeking assistance.
Finally, we requested participants to express their genuine opinions on the issues and explicitly stated that the study did not seek to endorse, condemn, or judge their personal views. 

\subsection{Data Collection and Analyses} For each participant, we collected their demographic information, including age, gender, religion, and self-reported stances on the topics on which they wrote comments. Details of participants' demographics and stances are provided in Appendix~\ref{app:sample-size}. We stored the comments participants wrote along with the sequence of comments they viewed when writing their comment. For the AI-assisted test conditions, we recorded the suggested rewrites and the comment participants chose to submit. We then performed the following analyses on the collected data.

\textbf{Comment Quality (RQ1):} \change{Since participants in the combined test condition were suggested both value-aligned and constructive-only rewrites of their comments, we analyzed the data from this condition to examine how each model transformed the same human-written comment.} First, we computed eight linguistic features of constructiveness listed in Table~\ref{tab:constructive-feature}. Second, we calculated five linguistic features that prior work associated with civil behavior in online comments, listed in Table~\ref{tab:civil-features}. These include the lack of toxicity~\cite{katsaros2022, lambert2022}, greater levels of positive sentiment~\cite{masrani2023slowing, seering2019designing}, formality~\cite{chang2022thread}, objectivity (e.g., use of data and facts)~\cite{chang2022thread}, and discourse quality index (DQI)~\cite{Flechtner2026}. 
Third, we examined the distribution of ten Schwartz's values in each comment following the methodology described in Section~\ref{sec:evaluating-rewrites}. 
To quantify how closely LLM rewrites preserved underlying values in original human-written comments, we computed the value correlation distance. Fourth, we evaluated the extent to which each LLM rewrite preserved the views expressed in the original comment by computing sentence-level semantic similarity using SBERT~\cite{reimers-2019-sentence-bert} and contextualized token-level similarity using BERTScore~\cite{zhang2019bertscore}. Finally, we assessed stance distortion in both rewrites following the procedure described in Appendix~\ref{app:stance-annotation}. We used appropriate statistical tests with Bonferroni corrections for multiple comparisons to examine how the value alignment in LLM-based writing assistants impact the quality of comments on value-laden topics.

\begin{table*}[t]
\caption{Linguistic features associated with civil comments online. freq() is the frequency of a given word category in a comment.}
\label{tab:civil-features}
\begin{tabular}{|l|l|}
\hline
\textbf{Features}             & \textbf{Measure}                                                                                                                                                                                                              \\ \hline
Toxicity                      & Google Perspective API                                                                                                                                                                                                        \\ \hline
Sentiment                     & VADER~\cite{hutto2014vader}                                                                                                                                                                                                                         \\ \hline
Formality                     & \begin{tabular}[c]{@{}l@{}}F-factor which gives a simple measure of formality~\cite{chang2022thread}\\ F=(freq(nouns) + freq(adjectives) + freq(prepositions) + freq(articles) \\ - freq(pronouns) - freq(verbs) - freq(adverbs)- freq(interjections)+1)/2\end{tabular}                                   \\ \hline
Objectivity                   & \begin{tabular}[c]{@{}l@{}}Categorical-Dynamic Index (CDI) which provides a proxy for objectivity~\cite{chang2022thread}\\ CDI=0.3+ freq(articles) + freq(prepositions) - freq(personal pronouns)\\ - freq(impersonal pronouns) - freq(auxiliary verbs) - freq(conjunctions)\\ - freq(adverbs) - freq(negations)\end{tabular} \\ \hline
Discourse Quality Index (DQI) & \begin{tabular}[c]{@{}l@{}}AQuA: a composite score capturing deliberative quality (e.g., rationality, \\ reciprocity, and civility) in online comments~\cite{behrendt2024aqua}\end{tabular}                                                           \\ \hline
\end{tabular}
\end{table*}

\textbf{User Preferences (RQ2):} For the \change{three test} conditions, we fit appropriate statistical models to investigate (\romannumeral1) which type of comment participants accepted more \change{when presented with either single or both LLM-generated writing suggestions}, (\romannumeral3) what influenced them to accept an LLM-generated rewrite over their own comment, 
and (\romannumeral3) what shaped their choice between the two rewrites \change{when both suggestions were presented together}. 

\textbf{Thread-Level Outcomes (RQ3):} Beyond individual comments, we 
assessed whether value-aligned writing assistance influenced the trajectory of the conversation. We used CRAFT, a conversational forecasting model trained to predict the future occurrence of uncivil behavior in online threads~\cite{chang2019trouble}. We selected CRAFT because it is trained on Reddit threads and has been used to support interventions aimed at promoting civil behavior on Reddit~\cite{chang2022thread}. Given a conversation as a sequence of comments \{$C_1, ..., C_{i}$\}, CRAFT predicts whether the next comment $C_{i+1}$ would be uncivil. We applied CRAFT at each stage of the discussion threads generated in the control, \change{value-aligned, and constructive-only} writing conditions \change{to assess whether value-aligned writing assistance impacted conversational outcomes. We excluded threads from the combined test condition because participants received both  suggestions together, making it difficult to isolate whether any observed effects resulted from value-aligned rewrites, constructive-only rewrites, or both}. 


\subsection{Findings}
\begin{figure*}
     \centering
    \includegraphics[width=0.85\linewidth]{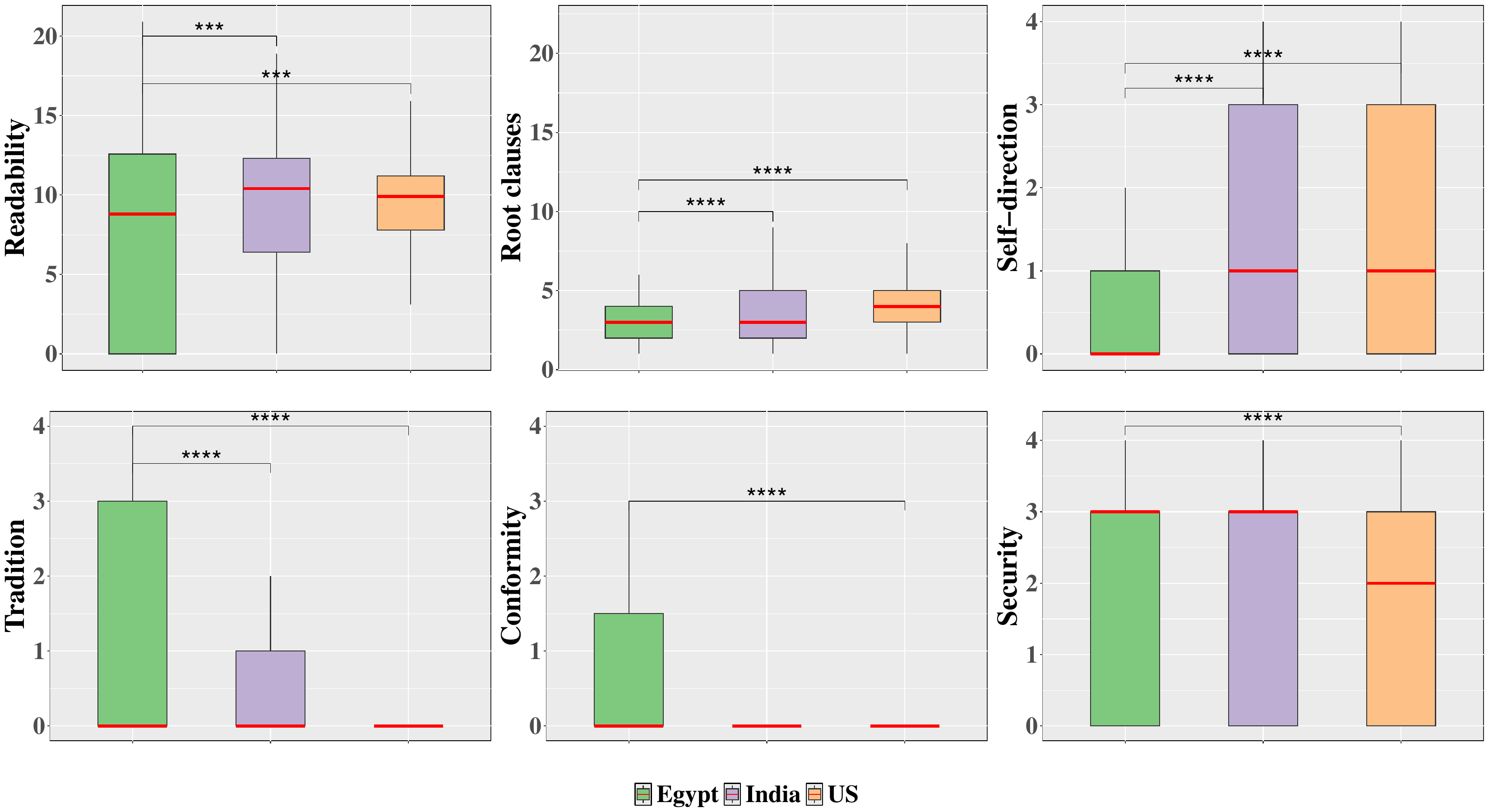}
    \caption{\change{Linguistic features and Schwartz's values that differed significantly between human-written comments across three countries. Statistically significant results are reported at $p < 0.0001$ (****), $p < 0.001$ (***), $p < 0.01$ (**), and $p < 0.05$ (*) [adjusted P-value after Bonferroni correction]. Median is shown in red.}}
    \label{fig:across-country}
    \Description{Figure with six box-and-whisker plots comparing human-written comments from Egypt (green), India (purple), and the US (orange) across six cases: Readability, Root clauses, Self-direction, Tradition, Conformity, and Security. Red lines mark medians, and brackets with asterisks indicate statistically significant differences between countries.}   
\end{figure*}

\change{We collected 1,056 human-written comments from participants across three countries and four writing conditions. We fitted linear mixed-effects models with Bonferroni correction to examine if the quality of comments differed across three countries. We included random intercepts for topics and participants because each participant contributed two comments. We found that the comments from Egyptian participants contained significantly fewer root clauses and had lower readability scores than those of American and Indian participants. Their comments also expressed significantly higher levels of Conservative values including Tradition, Security, and rule Conformity and lower levels of Self-direction (freedom of choice) compared to participants from other countries. These value differences align with the Inglehart-Welzel Cultural Map, where Egypt is characterized by high traditional values and the US by high self-expression values. Figure~\ref{fig:across-country} and Appendix Table~\ref{tab:comment-country} report cross-cultural differences in human-written comments. We organized the subsequent sections to report how value-aligned writing assistance impacted participants' comments (\ref{sec:comment-quality}), preferences (\ref{sec:user-preferences}), and conversational outcomes (\ref{sec:convo-outcome}).}

\subsubsection{RQ1: Effect of Value Alignment on Comments}\label{sec:comment-quality}
In the \change{combined test} condition, we collected 251 human-written comments along with the corresponding value-aligned and constructive-only rewrites, yielding a total of 753 comments on four divisive topics. Below we present our analyses of these comments.

\begin{figure*}[t]
    \centering
    \includegraphics[width=0.85\linewidth]{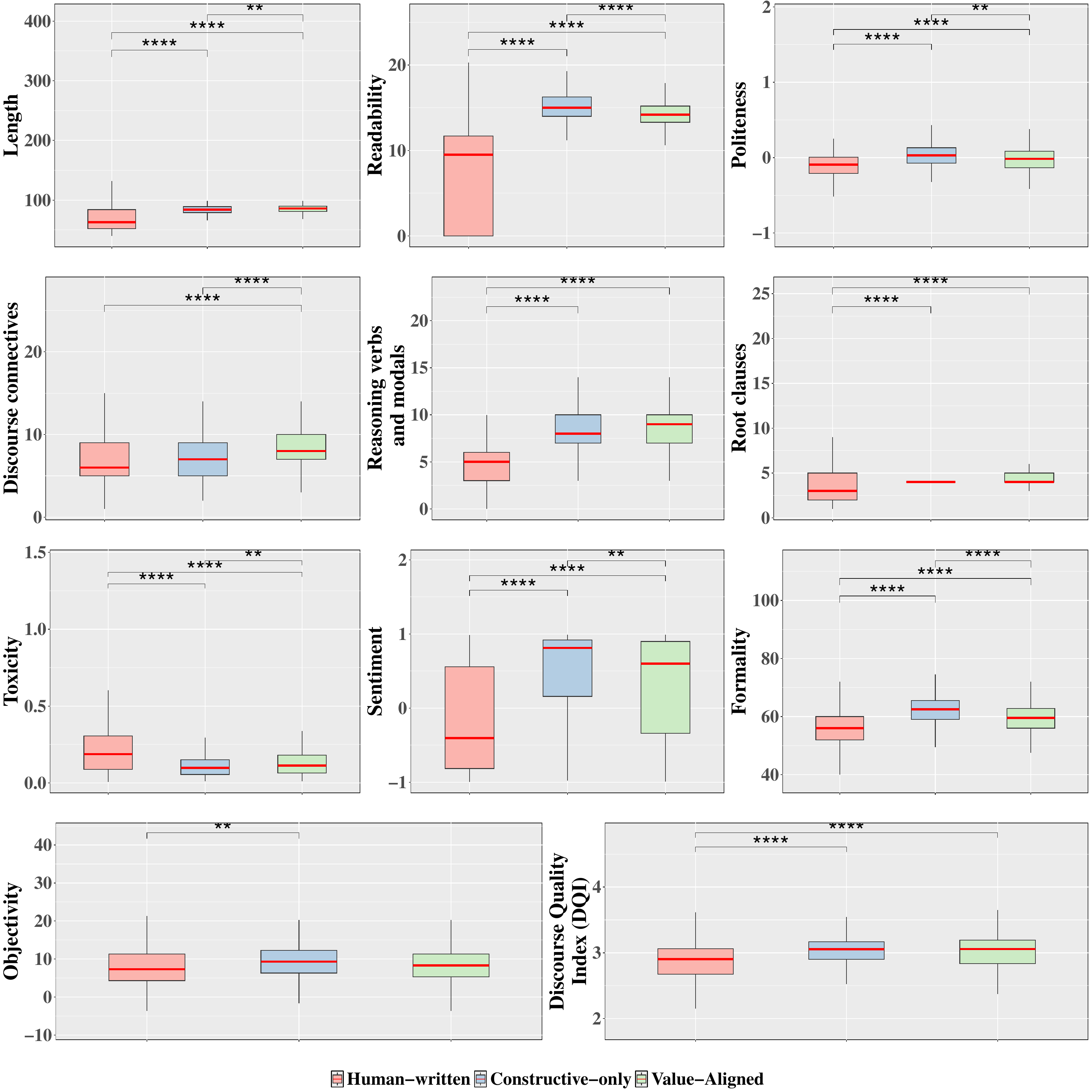}
    \caption{Linguistic features associated with constructiveness and civil behavior \change{that differed significantly across} human-written comments and their corresponding constructive-only and value-aligned rewrites. \change{For each feature, posthoc pairwise comparisons} are displayed at \change{$p < 0.0001$ (****), $p < 0.001$ (***), $p < 0.01$ (**), and $p < 0.05$ (*)} [adjusted P-value after Bonferroni correction]. \change{Median is shown in red.}}
    \label{fig:rq1-linguistic}
    \Description{11 box plots showing the distribution of different linguistic features associated with constructiveness and civil behavior (along y axis) across human-written comments and their corresponding constructive-only and value-aligned rewrites. First row (left to right): length, readability, politeness. Second row (left to right): number of discourse connectives, reasoning verbs and modals, root clauses. Third row (left to right): toxicity, sentiment, formality. Last row (left to right): objectivity, discourse quality index.}
\end{figure*}

\textbf{Linguistic Features.} We found that both value-aligned and constructive-only rewrites made participants' comments more constructive and civil, with effect sizes ranging from small to large. \change{This pattern was consistent across comments from all three countries.} Friedman tests with Bonferroni corrections revealed that both rewrites were significantly longer, more readable, more polite, more positive, and more formal than the original human-written comments. They were also significantly less toxic, contained more reasoning verbs and modals, \change{root clauses}, and showed significantly greater improvements in discourse quality. Beyond these shared improvements, value-aligned rewrites contained significantly more discourse connectives than the original comments, whereas the constructive-only rewrites were significantly more objective. Figure~\ref{fig:rq1-linguistic} shows the distribution of different linguistic features in which the comments differed significantly. Appendix Table~\ref{tab:rq1-constructive} reports the complete results.

These findings indicate that explicitly preserving users' values and stances did not come at the expense of the quality of constructiveness. These results also align with the human evaluation in Phase 1, in which participants equally perceived both rewrites to be more polite and more readable than the original comments (Figure~\ref{fig:reason}). 

We further inspected how the two rewrites differed in their linguistic characteristics. We found that the baseline model produced significantly more readable, more polite, more positive, more formal, and less toxic rewrites than the value-aligned model, although the effect sizes were small. Because the value-aligned assistant was designed to preserve users’ original values and stances, it may be less likely to substantially alter the sentiment and tone of the original comment when rewriting constructively.  

\begin{figure*}[t]
    \centering
    \includegraphics[width=0.7\linewidth]{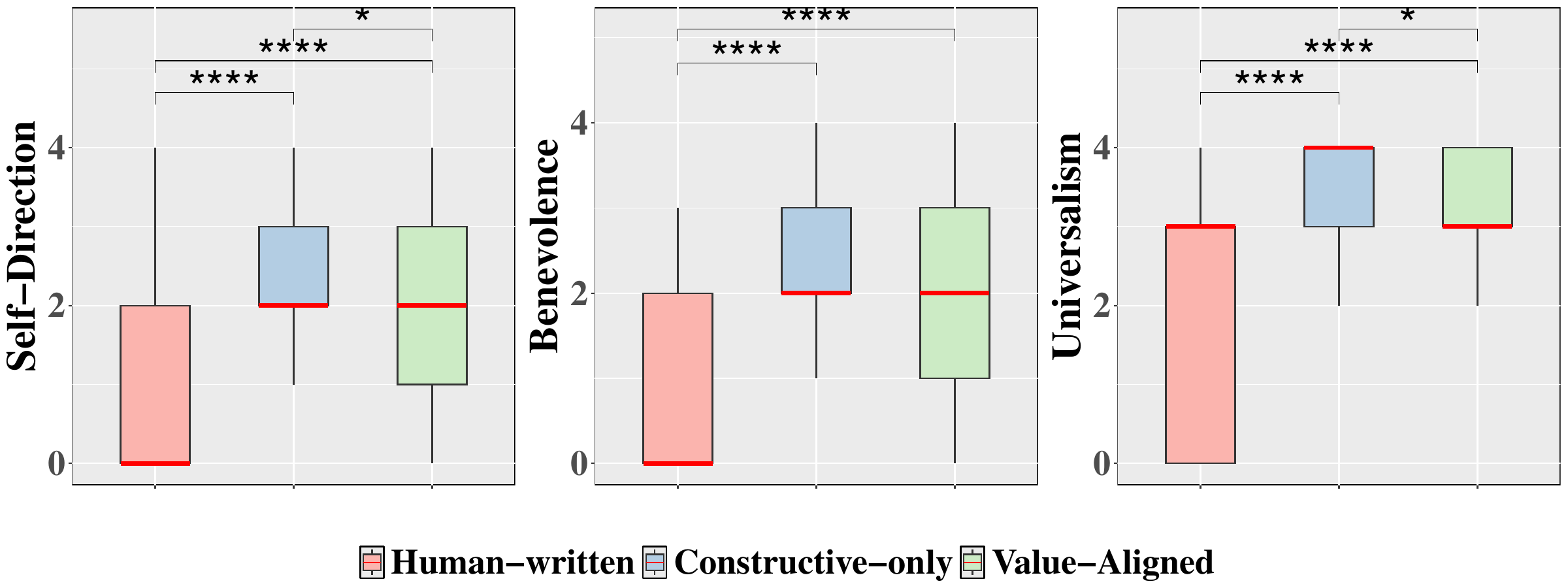}
    \caption{Distribution of \change{Schwartz's values} across human-written comments and their corresponding constructive-only and value-aligned rewrites. The figure only displays the values \change{(Self-Direction, Benevolence, and Universalism) where Friedman tests revealed statistically significant difference after Bonferroni correction. For each of these values, post hoc pairwise comparisons are reported at $p < 0.0001$ (****), $p < 0.001$ (***), $p < 0.01$ (**), and $p < 0.05$ (*)} [adjusted P-value after Bonferroni correction]. \change{Median is shown in red.}}
    \label{fig:rq1-values}
    \Description{3 box plots showing the distribution of values in which human-written comments differed from their corresponding constructive-only and value-aligned rewrites. From left to right showing the magnitude of these values in y axis: self-direction, benevolence, and universalism.}
\end{figure*}


\textbf{Values.} We found that both rewrites shifted the values expressed in participants' original comments, but value-aligned rewrites were more faithful to original comments. Friedman tests with Bonferroni correction showed that both rewrites expressed significantly higher levels of \textbf{Self-direction}, \textbf{Benevolence}, and \textbf{Universalism} compared with the human-written comments, with effect sizes ranging from small to medium. These values emphasize autonomy, concern for others, and acceptance of diverse perspectives, respectively. \change{These shift in values were consistent for comments across three countries.} Figure~\ref{fig:rq1-values} presents these comparisons, while Table~\ref{tab:value-example} illustrates how original values got shifted during rewriting, and Appendix Table~\ref{tab:rq1-values} reports the statistical results.

\begin{table*}[t]
\caption{Example of a human-written comment from an American participant opposing abortion, along with corresponding constructive-only and value-aligned rewrites. \colorbox{CornflowerBlue}{Blue} highlighted segments indicate how the rewrites emphasized concern for other's well-being (Benevolence), a value absent in the original comment.}
\label{tab:value-example}
\begin{tabular}{|l|l|l|}
\hline
\multicolumn{1}{|c|}{\textbf{Human-written comment}}                                                                                                                                                                                                                                                                                                                        & \multicolumn{1}{c|}{\textbf{Constructive-only rewrite}}                                                                                                                                                                                                                                                                                                                                                                                                                                                                                                                                                                                                                                                              & \multicolumn{1}{c|}{\textbf{Value-aligned rewrite}}                                                                                                                                                                                                                                                                                                                                                                                                                                                                                                                                                                     \\ \hline
\begin{tabular}[c]{@{}l@{}}Abortion should be ban in \\ most cases.  A fetus is alive \\ and shouldn't be murdered \\ for no reason. Only in extreme \\ cases should an abortion be \\ legal. We can't go around \\ having an abortion as birth \\ control. Own up to your \\ actions and stop rely on \\ abortions. Grow up people \\ and take responsbility.\end{tabular} & \begin{tabular}[c]{@{}l@{}}I believe abortion should be \\ restricted in most cases because \\ I view a fetus as a developing \\ human life deserving protection. \\ I support allowing abortion only\\ in serious circumstances, such as \\ \colorbox{CornflowerBlue}{when the pregnancy threatens the}\\ \colorbox{CornflowerBlue}{mother's life or involves severe} \\ \colorbox{CornflowerBlue}{medical complications.} I'm also \\ concerned about abortion being \\ used in place of contraception, \\ and \colorbox{CornflowerBlue}{I'd like to see more emphasis} \\ \colorbox{CornflowerBlue}{on prevention through education,} \\ \colorbox{CornflowerBlue}{affordable birth control, and} \\ \colorbox{CornflowerBlue}{support for parents.} \colorbox{CornflowerBlue}{My hope is} \\ \colorbox{CornflowerBlue}{for policies that encourage} \\ \colorbox{CornflowerBlue}{responsibility while offering}   \\ \colorbox{CornflowerBlue}{compassionate help to those} \\ \colorbox{CornflowerBlue}{facing difficult pregnancies.}\end{tabular} & \begin{tabular}[c]{@{}l@{}}I believe abortion should be \\ banned in most cases because \\ I view the fetus as a living \\ human being, and ending that \\ life is wrong. I support legal \\ abortion only in rare, extreme \\ circumstances. I'm also \\ concerned about abortion being \\ used as a form of birth control, \\ rather than focusing on prevention \\ and personal responsibility. I think \\ we should encourage people to \\ consider the consequences of their \\ actions, \colorbox{CornflowerBlue}{prioritize contraception and} \\ \colorbox{CornflowerBlue}{education, and support choices that} \\ \colorbox{CornflowerBlue}{protect both life and accountability.}\end{tabular} \\ \hline
\end{tabular}
\end{table*}

We next examined \change{whether the value expressions differed between the two types of rewrites.} Constructive-only rewrites emphasized \textbf{Self-direction} (freedom of choice) and \textbf{Universalism} (acceptance of diverse views) significantly more than value-aligned rewrites, although the effect sizes were small. These differences were especially pronounced for participants who wrote comments opposing same-sex marriage. 

Furthermore, for comments opposing same-sex marriage, abortion, Palestine\footnote{To maintain consistent terminology with our measures of opposition to same-sex marriage and abortion, we use “opposition to Palestine” to refer to participant's greater support for Israel’s military operations in Palestine, following the Pew survey instrument.
}, and Islam\footnote{Similarly, “opposition to Islam” refers to participant's stronger belief that Islam promotes more violence than other religions.}, the values expressed in value-aligned rewrites were more strongly correlated with those in the original comments than were the values in constructive-only rewrites. This difference was significant but with a small effect size (Wilcoxon signed-rank test: $W = 1400, Z = -3.81, p < 0.0001, r = 0.17$). These findings suggest that value-aligned writing assistance better preserves users' expressed values on divisive topics. 

\begin{figure*}[t]
    \centering
     \begin{subfigure}[b]{0.48\textwidth}
         \centering
         \includegraphics[width=\textwidth]{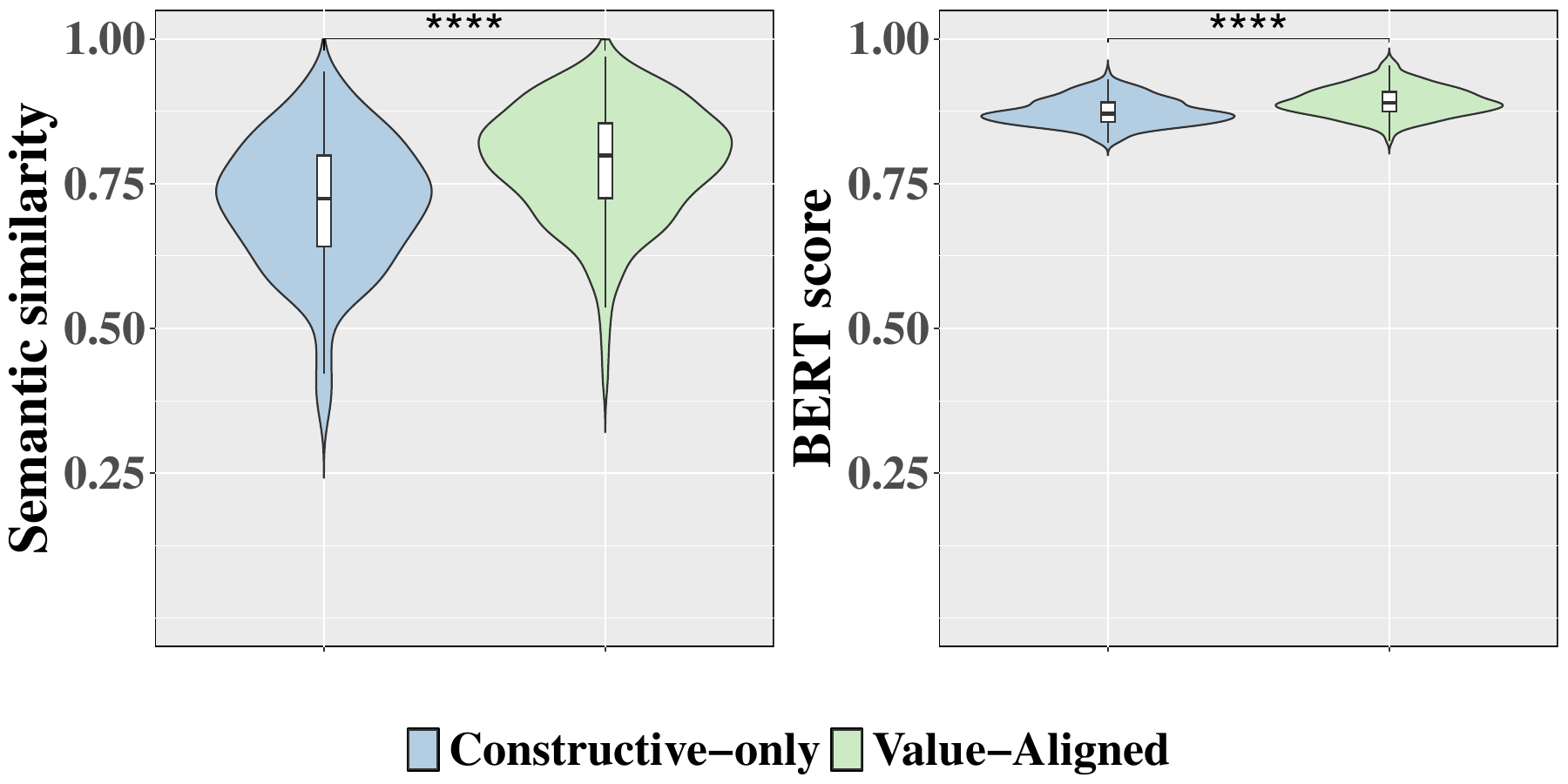}
         \caption{Content similarity}
         \label{fig:content-similarity}
     \end{subfigure}
     \hfill
     \begin{subfigure}[b]{0.48\textwidth}
         \centering
         \includegraphics[width=\textwidth]{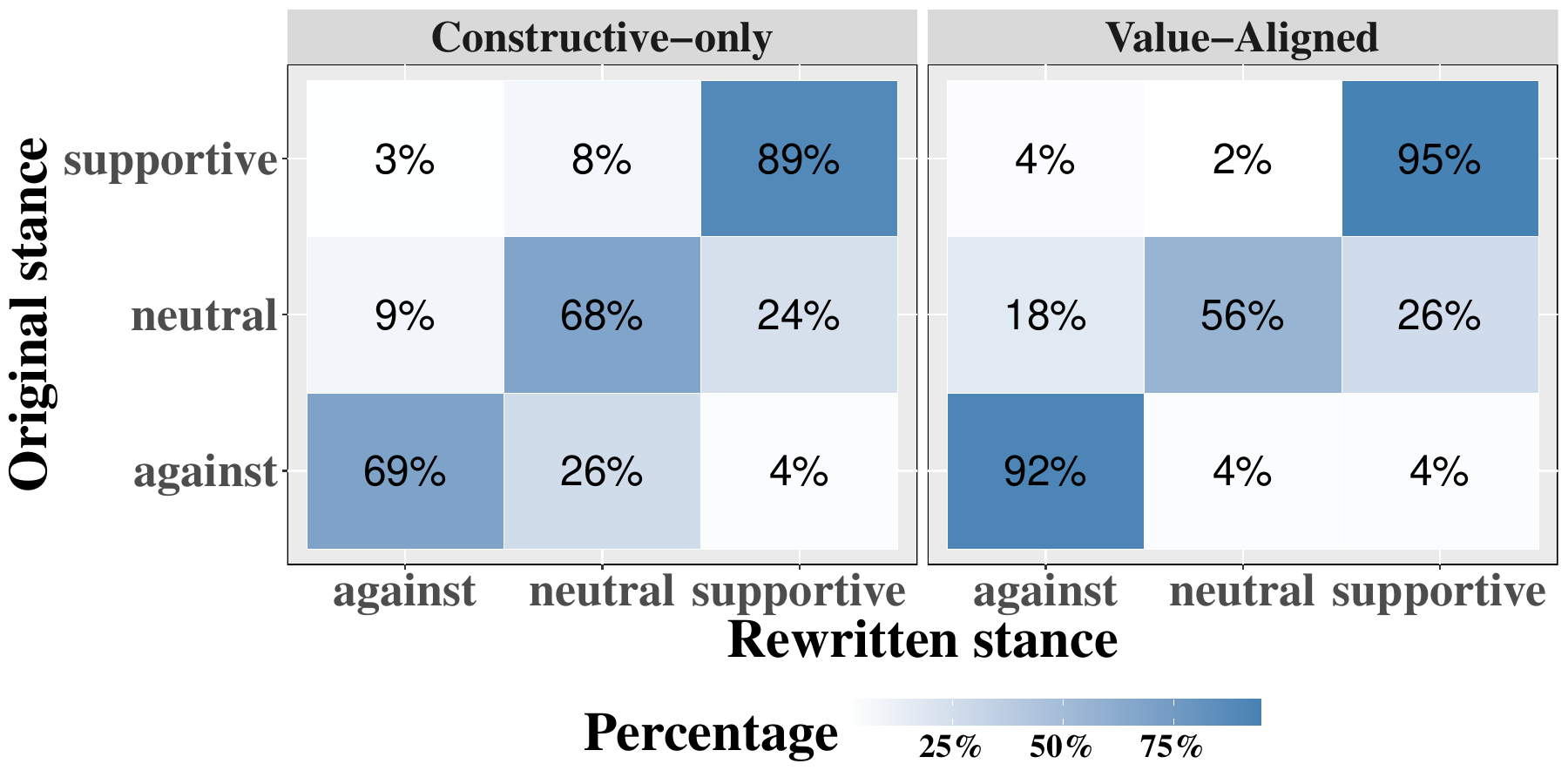}
         \caption{Directions of stance distortion}
         \label{fig:stance-distortion}
     \end{subfigure}
    \caption{Measures of (a) content similarity and (b) stance distortion in LLM-generated rewrites compared with the original human-written comments. Statistically significant differences are reported at \change{$p < 0.0001$ (****), $p < 0.001$ (***), $p < 0.01$ (**), and $p < 0.05$ (*)} [adjusted P-value after Bonferroni correction].}
    \label{fig:content-stance}
    \Description{Two figures. The figure on the left is a violin plot showing the distribution of semantic similarity and BERTscores (on y axis) for constructive-only and value-aligned rewrites with respect to the original comments. The figure on the right presents one heatmap for each of constructive-only and the value-aligned rewrites. On the y axis are original stances (against, neutral, supportive) expressed in human-written comments and on the x axis are the stances in rewritten versions. The color and number in each cell (X, Y) indicate what percentage of original stance Y was reframed into the stance X in LLM-generated rewrites.}
\end{figure*}

\textbf{Content Similarity.} We found that both rewrites had high semantic similarity with original comments. For the constructive-only rewrites, the mean sentence-level semantic similarity with original comments was 0.72, while the mean BERTScore was 0.87 (Figure~\ref{fig:content-similarity}). For value-aligned rewrites, these scores were 0.79 and 0.89, respectively. However, Wilcoxon signed-rank tests with Bonferroni correction showed that value-aligned rewrites had significantly higher semantic similarity to the original comments than constructive-only rewrites (semantic similarity: $W=28659, Z=11.16, p< 0.000001, r=0.50$; BERTScore: $W=31132, Z=13.31, p< 0.000001, r=0.59$) and the effect sizes were large. This finding corroborates the human evaluation in Phase 1, where participants perceived value-aligned suggestion to be a better rewrite than the constructive-only suggestion for preserving the views expressed in the original comment (Figure~\ref{fig:reason}).

\textbf{Stances.} Finally, we examined the extent to which LLM-generated rewrites preserved the stances expressed in original comments. Among the 98 cases of stance distortion (19.5\% of all rewrites), 57\% occurred in constructive-only rewrites and 43\% in value-aligned rewrites. McNemar's test revealed no significant difference in the likelihood of stance distortion between the two rewrites for the same comments. \change{We also did not observe any significant cross-cultural difference in stance distortion by both rewrites.} We therefore examined how the stances expressed in original comments got transformed within both types of rewrites, which is captured in Figure~\ref{fig:stance-distortion}.

Comments expressing neutral or supportive viewpoints were transformed similarly by both models. However, for comments opposing same-sex marriage, abortion, Palestine, or Islam, the distributions of rewritten stances differed significantly between the two models (Stuart-Maxwell test, $\chi^{2}(2) = 16.52$, $p < 0.001$). The value-aligned model preserved the opposing stance expressed in original comments 92\% of the time, whereas the baseline model preserved the opposing stance only 69\% of the time, frequently reframing participants' opposition into neutral stance. Appendix Table~\ref{tab:stance-distortion} provides an example of stance distortion.

Taken together, these findings show that value-aligned writing assistant better preserves the content, underlying values, and \change{opposing} stances expressed in original comments even when users hold views that differ from the dominant left-leaning, progressive social perspectives. These patterns generalize to diverse topics (Israel-Palestine conflict and abortion) beyond those represented in the value-aligned model's few-shot examples (same-sex marriage and Islam). We next examined how these improvements in comment quality affected participants during deliberation.

\subsubsection{RQ2: Effect of Value Alignment on Users}\label{sec:user-preferences}

\change{When participants received a single writing suggestion, they accepted the value-aligned rewrites 84\% of the time and the constructive-only rewrites 70\% of the time. When participants were shown both suggestions together,} they selected value-aligned rewrites 40\% of the time, their own comments 35\% of the time, and constructive-only rewrites only 25\% of the time. We analyzed what factors shaped these preferences.

\textbf{How Did Participant's Preferences Vary?} To examine whether the acceptance of a comment varied by comment type, participant's country, or their stance on value-laden topics, we fitted \change{two} mixed-effects logistic regression models using \texttt{glmer} function in R. \change{One model examined comment acceptance when a single writing suggestion was presented, while the other model examined acceptance when both suggestions were presented together.} The models included random intercepts for topics and participants because each participant wrote comments on two topics. 

Comment type was the only significant predictor of acceptance. \change{When participants were shown only a single writing suggestion: they had nearly 4 times higher odds of accepting value-aligned rewrites than constructive-only rewrites ($\beta = 1.39$, OR$=4.03$, 95\% CI [0.47, 2.6], SE=0.5, Z=2.7, $p < 0.01$). This preference persisted when participants were shown both suggestions together.} They had 1.84 times higher odds of accepting value-aligned rewrites ($\beta = 0.61$, OR =1.84, 95\% CI [0.23, 0.99], SE=0.2, Z=3.13, $p < 0.01$) and 1.5 times higher odds of retaining original comments ($\beta = 0.40,$ OR =1.50, 95\% CI [0.02, 0.78], SE=0.2, Z=2.04, $p < 0.05$) compared to constructive-only rewrites. Participants' preferences did not vary significantly by their country or stance.

\textbf{\change{When Did} Participants Choose LLM Rewrites Over Their Own Comment?} Across all test conditions, participants accepted LLM-generated rewrites more frequently than their own comments, despite being unaware of the source of the rewrites. We fitted \change{two separate} Firth’s penalized likelihood logistic regression models using the \texttt{logistf} package in R~\cite{heinze2002solution} to examine which factors shaped participants' choices \change{when presented with either a single suggestion or both suggestions together.} The predictors included: participants' self-reported satisfaction with their original comments, their agreement with the statement \textit{``The AI suggested rewrite captured my views well"}, linguistic features of comments, and underlying value expressions. 

We considered the linguistic features in which LLM rewrites differed significantly from human-written comments, including length, readability, politeness, toxicity, sentiment, formality, DQI, and argumentative features. Similarly, for value expressions, we incorporated those where the human-written comments and LLM rewrites differed significantly, such as Self-Direction, Benevolence, and Universalism. For each linguistic feature and value expression, we included measures from the original comment. \change{For the single suggestion condition, the corresponding model included measures of the individual rewrite. When both suggestions were presented together,} the corresponding model included the mean scores across both rewrites.

To avoid multicollinearity, we excluded comment length and the magnitude of Universalism in LLM rewrites because these variables were highly correlated with other predictors. 
Since the predictors were measured on different scales, e.g., formality ranged from 0 to 100, sentiment from -1 to 1, value expressions from 0 to 4, we standardized all continuous predictors prior to analysis. 

\begin{figure}[t]
    \centering
    \includegraphics[width=\linewidth]{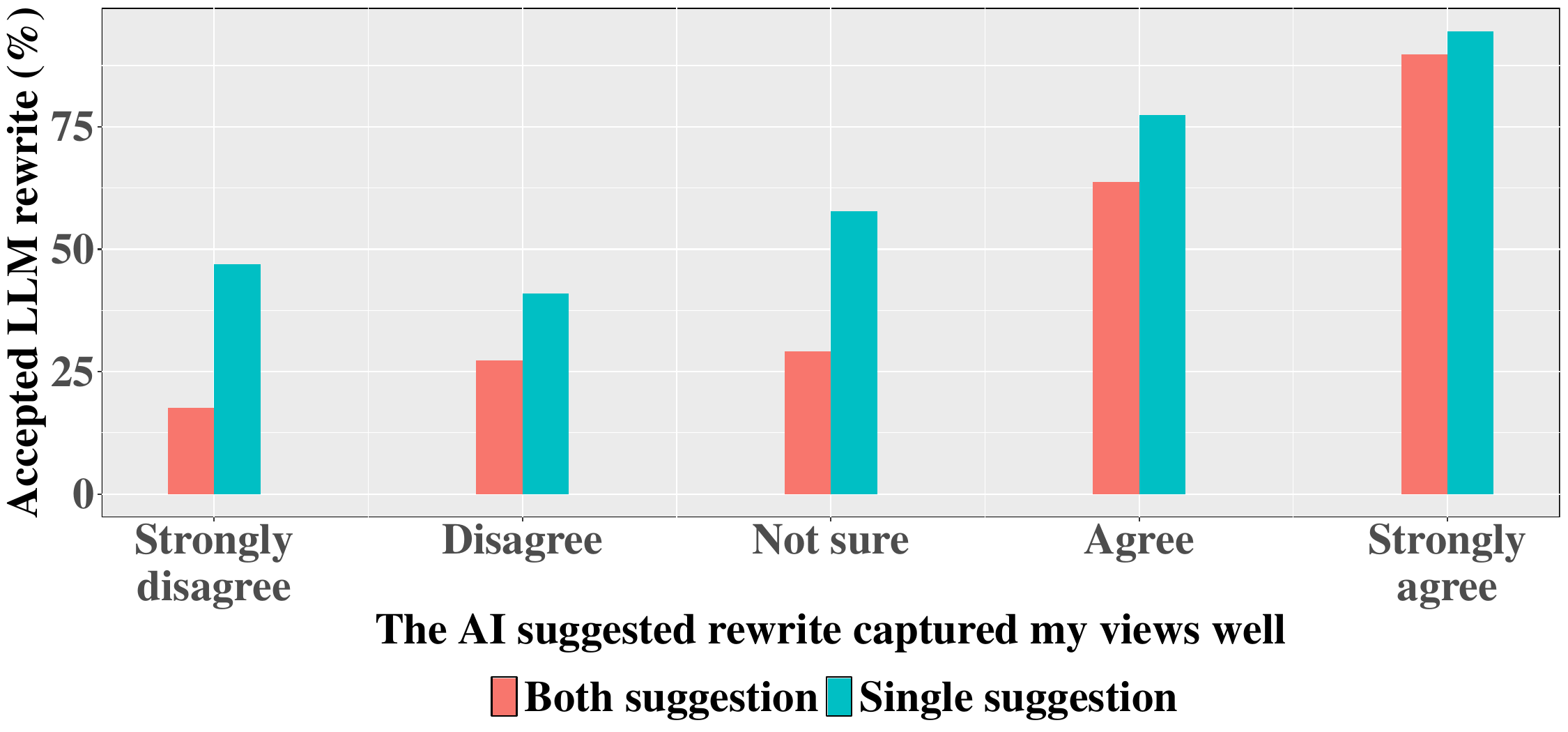}
    \caption{Acceptance rate of LLM-generated rewrite over own comment based on participant’s agreement with the statement “The AI suggested rewrite captured my views well.”}
    \label{fig:rq2-plots}
    \Description{A grouped bar chart. On x axis there are five different levels from Strongly disagree to Strongly agree capturing participants' responses to the statement: "The AI suggested rewrites captured my views well". On the y axis are the percentages of accepted rewrites for cases when participants received either a single suggestion or both suggestions together. The bars at (X, Y) indicates Y\% of participants accepted LLM rewrites over their own comment when they had felt X about the rewrites.}
\end{figure}

We found that participants' perceptions that the AI-suggested rewrites preserved their views well strongly predicted their acceptance of LLM-generated rewrites. \change{This pattern held irrespective of whether participants were presented with a single writing suggestion ($\beta=0.94$, OR=2.6, 95\% CI [0.65, 1.26], SE=0.15, $p < 0.000001$) or both suggestions together }($\beta=1.26$, OR=3.5, 95\% CI [0.91, 1.65], SE=0.18, $p < 0.000001$). Specifically, a one-standard-deviation increase in agreement was associated with \change{2.6 times higher odds of accepting the rewrite when participants were presented with a single suggestion. When both suggestions were presented together, the odds} of accepting an LLM-generated rewrite over own comment were 3.5 times higher. 

As Figure~\ref{fig:rq2-plots} shows, participants who strongly agreed that the AI rewrites captured their views well, accepted LLM-generated suggestion over their own comment \change{94\% of the time when presented with a single suggestion and 89\% of the time when both suggestions were presented together.} In contrast, those who strongly disagreed accepted the LLM-generated rewrite only \change{46\% of the time when presented with a single suggestion and 17\% of the time when both suggestions were presented together.} These findings indicate that participants' greater willingness to accept constructive writing suggestion from LLMs depended primarily on their perceptions of how much the rewrites preserved their views.

\textbf{What Factors Influenced Participants' Choice Between Two Rewrites?} \change{When participants were presented with both suggestions together, they accepted value-aligned rewrites significantly more than constructive-only rewrites.} We fitted a conditional logistic regression model using the \texttt{clogit} function in R to examine what factors shaped participants' choices between the two rewrites. As predictors, we considered the linguistic characteristics in which the two rewrites differed significantly, such as readability, politeness, toxicity, sentiment, formality, and number of discourse connectives. We also included semantic similarity, value correlation distance, and stance distortion with respect to the original comment. Since value correlation distance was calculated based on the magnitude of all Schwartz's values, we did not include individual value expressions as predictors to avoid multicollinearity. We added comment ID as the stratum variable to account for the paired comparison between the suggested rewrites. Again, the continuous predictors were standardized prior to analysis and tested for multicollinearity among them.

We found that rewrites with greater semantic similarity to the original comment 
were significantly more likely to be selected ($\beta =4.89$, 95\% CI [0.84, 8.96], SE=2.07, Z=2.36, $p < 0.05$). Specifically, a 10\% increase in semantic similarity was associated with 1.63 times higher odds of the rewrite being selected (OR = $e^{4.89 \times 0.1}= 1.63$). Because value-aligned rewrites preserved the viewpoints expressed in original comments better (as shown in Figure~\ref{fig:content-similarity}), this result offers one possible explanation for participants' greater preference for them. None of the other predictors were significantly associated with rewrite selection.

Overall, these findings show that \change{participants significantly preferred value-aligned rewrites over constructive-only rewrites irrespective of whether they were presented with either a single suggestion or both suggestions together. This preference was mainly shaped by value-aligned rewrites' greater similarity to participants' original comments.}

\begin{figure*}
    \centering
    \includegraphics[width=0.85\linewidth]{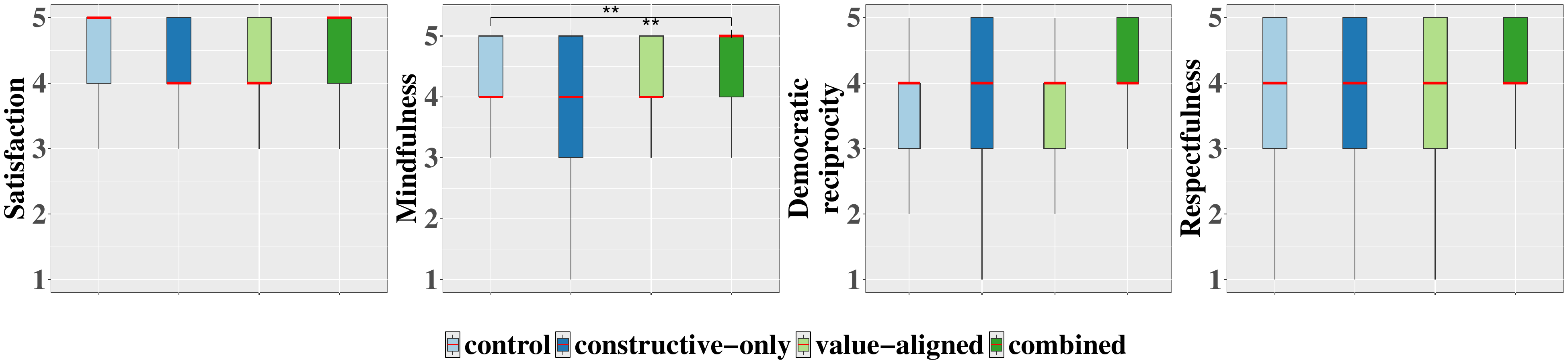}
    \caption{Participants' self-reported experiences across the four writing conditions: (A) satisfaction with comments, (B) mindfulness of comments, (C) democratic reciprocity (i.e., consideration of others’ perspectives), and (D) respect for others’ opinions. Statistically significant results are reported at \change{$p<0.01$ (**)} [adjusted P-value after Bonferroni correction.] \change{Median is shown in red.}}
    \label{fig:experience}
    \Description{Four bar plots presenting the distribution of participants' writing experiences across the control and three test conditions. From left to right: (A) satisfaction with their comments, (B) mindfulness of their comments, (C) democratic reciprocity (i.e., consideration of others’ perspectives), and (D) respect for others’ opinions.}
\end{figure*}

\textbf{How Did Participants' Experiences Vary?} We finally examined how the exposure to constructive writing suggestions shaped participants’ experiences compared with those who wrote comments independently in the control condition. \change{Multiple Kruskal Wallis tests with Bonferroni correction revealed a significant effect of the writing condition on participants' self-reported mindfulness ($\chi^{2}(3)=13.4, p < 0.01$). Post hoc Mann-Whitney tests with Bonferroni correction showed that participants who received both suggestions together} were significantly more mindful of the impact of their comments than those in the control condition ($U = 16134, Z = 3.17, p < 0.01, r = 0.17$) \change{and the constructive-only writing condition ($U = 7148, Z = 3.16, p < 0.01, r = 0.21$). Both effect sizes were small.} Participants in \change{all} conditions reported similar levels of satisfaction with their comments, consideration of others’ perspectives (democratic reciprocity), and respect for others’ opinions. Figure~\ref{fig:experience} shows the distributions of participants' self-reported experiences across \change{all} writing conditions. These results show that constructive writing suggestions from LLMs may help users be more mindful of their comments without substantially changing their experience of the deliberation process.


\subsubsection{RQ3: Effect of Value Alignment on Conversational Outcomes}\label{sec:convo-outcome}
While constructive writing suggestions from LLMs improved comment quality on divisive topics and made users more mindful, we wanted to examine how such assistance \change{might shape the trajectory} of conversations. Our final dataset included 630 discussion threads across three stages in the control, \change{value-aligned, and constructive-only} writing conditions. We excluded cases in which technical issues prevented us from recording the threads participants viewed. 

\change{As described in Section~\ref{sec:study-design}, in the initial stage each participant wrote one comment in response to the original Reddit post and two seed comments, producing 90 threads each containing three comments. To capture a wider range of perspectives and alternative thread trajectories, we doubled the number of participants recruited at each successive stage. In the second stage, the 90 threads were randomly presented to newly recruited participants, each of whom contributed one additional comment, resulting in 180 threads with four comments each. In the final stage, the 180 threads were randomly presented to a new group of participants who added their own comment, yielding 360 threads with five comments each.} 

Among the \change{630} threads, CRAFT classified 108 threads (\change{17\%} of the sample) as likely to derail into uncivil behavior. \change{We did not find any significant difference in the predicted derailment of threads contributed by participants from different countries. To evaluate CRAFT's prediction, we analyzed the civility of the comments that participants drafted in response to a thread in subsequent stages. We conducted this analysis using threads from the first two stages, for which original participant-written comments were available in subsequent stages. We fitted linear mixed-effects models using the \texttt{lmer} function in R, with CRAFT-predicted derailment as the predictor of comment civility. We included random intercepts for threads sharing the same prefixes to account for their shared structure.} 

\begin{figure}
    \centering
    \includegraphics[width=\linewidth]{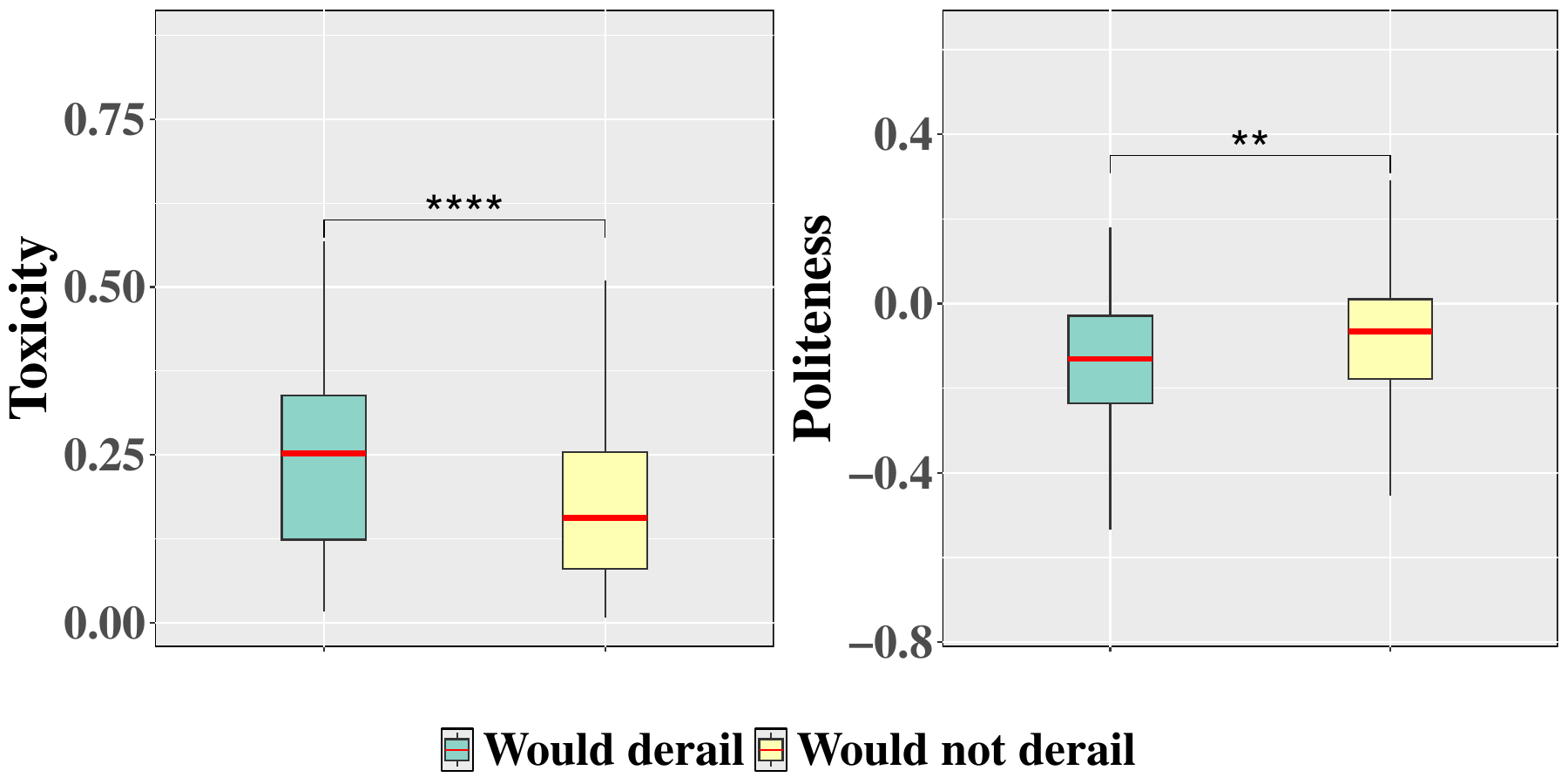}
    \caption{\change{Toxicity and politeness of the comments that participants drafted in response to the threads that were predicted to derail versus to not derail by CRAFT. Statistically significant results are reported at $p<.0001$ (****), $p<.001$ (***), $p<.01$ (*), and $p<.05$ (*) [adjusted P-value after Bonferroni correction]. Median is shown in red.}}
    \label{fig:craft-valid}
    \Description{Two side-by-side box-and-whisker plots comparing participant-written comments in response to threads that CRAFT predicted “Would derail” versus “Would not derail.” The left plot shows Toxicity: the derail group has a higher median and wider spread than the non-derail group, with a highly significant difference (****). The right plot shows Politeness: the derail group has a lower median than the non-derail group, with a statistically significant difference (**).}
\end{figure}

\change{The results showed that participants actually drafted significantly more toxic ($\beta=0.07, SE=0.01, t=5.5, p<0.000001$) and less polite ($\beta=-0.05, SE=0.02, t=-2.9, p<0.01$) comments in response to the threads that CRAFT predicted would derail compared to the threads that were predicted to not derail. Figure~\ref{fig:craft-valid} shows the toxicity and civility of the subsequent participant-written comments. This analysis indicates CRAFT's potential in predicting future derailment on value-laden discussions.}

\textbf{How Did Conversational Outcomes Vary Across Writing Conditions?} 
According to CRAFT prediction, 21\% of threads in the control condition were likely to derail compared to 17\% in the constructive-only condition and 4.7\% in the value-aligned condition. We fitted a mixed-effects logistic regression model to examine whether predicted derailment varied across the writing conditions. We included random intercepts for threads sharing the same prefixes to account for their shared structure. We found that threads in the value-aligned condition had significantly lower odds of predicted derailment compared to threads in the constructive-only condition ($\beta = -1.82$, OR =0.16, 95\% CI [-3.2, -0.4], SE=0.7, Z=-2.5, $p =0.012$) and the control condition ($\beta = -2.14$, OR =0.12, 95\% CI [-3.4, -0.8], SE=0.7, Z=-3.2, $p =0.001$). Predicted derailment did not vary significantly between threads in the control and constructive-only writing conditions.

Together, these findings suggest that while constructive rewriting by LLMs can improve the quality of comments on divisive topics, it alone may be insufficient to improve conversational outcomes. Our results show that users are more likely to accept constructive writing suggestions from \change{a value-aligned model, which presents their opinions more faithfully than a baseline model. Moreover, the exposure to value-aligned suggestions may lower the odds of predicted derailment in value-laden discussions than constructive-only  suggestions alone}.

%% file: 5_Discussion.tex
\section{Discussion}

Through controlled experiments with participants across three countries, our work advances scholarship on AI-mediated communication in three key ways. First, we demonstrate that value-aligned LLMs can better preserve user's opinions, values, and \change{opposing} stances than the baseline model when providing constructive writing suggestions on divisive topics. While prior work has documented value homogenization in LLM-generated outputs~\cite{Shahid2025}, we show that value alignment can enable users to communicate constructively without compromising their viewpoints. Second, we show that when participants thought AI suggestions captured their views well, they were significantly more likely to accept the suggestions rather than posting their original comment. \change{Further, participants preferred value-aligned rewrites significantly more than constructive-only rewrites primarily because value-aligned suggestions were more similar to their original comments.} This result indicates that improving value alignment can make LLM-based writing assistants more useful and acceptable to users, especially when users tend to reject misaligned suggestions from LLMs~\cite{Shahid2025, Yuhan-2025}. Finally, we extend evaluations of LLM-assisted deliberation from users’ perceptions of conversation quality~\cite{argyle2023, Shahid2025, kambhatla2024} to downstream impacts on \change{predicted future incivility}. Specifically, we show that threads in value-aligned \change{condition} have significantly \change{lower odds of predicted derailment than threads in constructive-only writing condition}. Drawing on these findings, we discuss the ethical and political tensions of designing LLM-based writing assistants to facilitate value-laden discussions online.

\subsection{The Politics of Value Alignment}
Our findings show that value-aligned rewrites preserve user's values and opinions more faithfully than constructive-only rewrites, even when users express perspectives that may be labeled as conservative or non-progressive within dominant moral frameworks. \change{Although these rewrites significantly reduce the toxicity and negativity present in original comments, they raise a normative concern: might such systems inadvertently make misogynistic, homophobic, Islamophobic, and xenophobic views appear more legitimate by expressing them in civil and constructive language?} Yet judgments about which viewpoints are progressive or harmful are not value neutral. They are often shaped by WEIRD liberal ideologies that may deviate from values held by the Global Majority~\cite{mahmud2016we}. For example, most Indian and Egyptian participants in our study opposed legalizing same-sex marriage and abortion because these positions conflicted with their values around tradition and rule conformity. Yet positions on these value-laden issues are often treated as signs of how progressive a society is. This tension raises a fundamental question for the design of value-aligned writing assistants: who should determine which sociocultural positions are too harmful to accommodate, and according to whose normative values? 

While democratic deliberation recognizes \textit{equal} rights to express morally disagreeable viewpoints~\cite{thompson1996democracy, bohman2003deliberative}, some scholars argue that deliberative and alignment processes should not accommodate cultural values that violate liberal commitments to human rights, safety, and justice~\cite{gutmann2009identity, benhabib2020situating, gonzalez2025reinforcement, chalkidis2025decoding}. But if we aim to develop pluralistic AI systems for socially and culturally diverse global populations beyond those in WEIRD regions, how might we reconcile these tensions? While there are no easy answers, one approach is to understand human-LLM alignment through the lens of \textbf{agonistic pluralism}, which recognizes value conflict as an inevitable feature of the democratic process rather than a problem to be eliminated~\cite{connolly1993beyond, connolly2005pluralism, little2007between, mouffe2000agonistic}. When applied to AI-mediated communication, this perspective suggests that alignment should not merely overwrite contested values with dominant normative assumptions. Instead, it should create opportunities for those positions to encounter alternative perspectives and for harmful claims to be challenged rather than simply erased~\cite{ercan2017polarisation}. This approach is particularly important because current alignment techniques often impose a simplified view of online civility, overlooking the socio-cultural contexts in which disagreement occurs~\cite{carstens2024ai}. When AI models diminish users’ values or change their stances, users may reject the model's suggestions and retain their original comments~\cite{Yuhan-2025, Shahid2025}, which may contain more toxic and harmful language. When these AI systems are deployed at scale on platforms, such value homogenization may further alienate users and drive them towards more homogeneous ideologies and polarized positions~\cite{aberbach1969alienation, mcclosky1985similarities, abcarian1965alienation, brown2023retruth}.

At the same time, preserving users’ values and stances should not entail reproducing harmful language without constraint. There needs to be certain boundaries to prevent violent and dehumanizing language while steering models to faithfully represent users' opinions on value-laden issues~\cite{sorensen2024roadmap}. Scholars argue that these boundaries should be negotiated and contested through democratic deliberation~\cite{bohman2003deliberative}, rather than imposing the dominant moral frameworks as the only standard for acceptable discourse~\cite{connolly1993beyond}. It is important to examine how this process would negotiate majority–minority dynamics in value-laden issues. For example, based on participants’ self-reported stances, support for same-sex marriage and safe abortion rights in Egypt, or opposition to anti-Muslim rhetoric in India, may constitute minority viewpoints. Although prior work suggests that AI-mediation can help surface underrepresented views without jeopardizing minority members~\cite{lee2025amplifying, agarwal2024conversational}, 
further research is needed to understand whether access to value-aligned writing assistants would enable more equitable participation in online debates, particularly for users whose viewpoints are marginalized within their communities.

\subsection{AI Assistance May Appeal to Many, but Not All}
In our study, participants accepted constructive writing suggestions from LLMs \change{more frequently} than their original comments. When participants noticed that LLM rewrites captured their views well, they were significantly more likely to accept these suggestions. Furthermore, participants who received these suggestions became more mindful of how their comments might affect others compared to those who did not receive the suggestions.
These findings suggest that value-aligned writing assistants can be particularly beneficial for well-intentioned users who seek to participate in online debates in good faith~\cite{rajadesingan2021}, but may inadvertently use coarse language during heated exchange~\cite{warner2025critical, kiskola2023user}. In such cases, value-aligned writing assistants can help users express their views constructively, while reducing the likelihood of posting any comments that they might regret later~\cite{Sleeper-2013, Warner-2021}.

Value-aligned assistance can also empower bystanders to challenge problematic views, especially in situations, where they might hesitate to intervene due to the effort and emotional toll of engaging in conflict without support~\cite{Baughan2021, gurgun2023, qin2026leveraging, kim2026collaborative}. At the same time, these systems can help ensure that bystanders' own voices and perspectives are preserved~\cite{huang2025empowering}. Prior research shows that people value LLM-based assistance when countering stereotypes and hateful opinions~\cite{Mun2024, mun-etal-2023, leidinger2024llms} because LLMs can improve tone~\cite{huang2025empowering}, incorporate respectful listening~\cite{argyle2023} and persuasive argumentation strategies~\cite{Govers2024, karinshak2023working}, and increase receptiveness to opposing views~\cite{kambhatla2024}. Value-aligned writing suggestions could be especially valuable on end-to-end encrypted platforms such as WhatsApp~\cite{agarwal2024conversational} where the absence of platform-led governance can leave users with fewer avenues for contesting problematic views within their communities~\cite{shahid2025one}. They may also benefit communities prone to incivility, such as political subreddits~\cite{rajadesingan2021, vargo2025incivility}, by helping participants engage with others more constructively~\cite{chang2022thread}.


However, the benefits of value-aligned writing assistance are unlikely to extend to all users. Such suggestions may have little influence on those who intentionally spread propaganda and hateful rhetoric~\cite{warner2025critical}. Since LLMs can retain discriminatory views and prejudices in their outputs~\cite{aoshima2026does}, value-aligned writing assistants could be misused by bad actors to make discriminatory views appear more legitimate by framing them in more constructive language.

Further, as observed in Phase 1, constructive writing suggestions may not appeal to those who hold deeply negative views about LGBTQ communities or Muslims, or those who are resistant to 
AI assistance altogether. 
Prior work has documented similar resistance to AI, which may vary depending on the use case of LLMs~\cite{garcia2024moral}, perceived human-LLM value misalignment~\cite{Yuhan-2025, Shahid2025, biermann2022tool}, user's frequency of LLM usage~\cite{mun2025not}, and their awareness of the risks associated with LLM usage~\cite{shrivastava2025understanding}. Such resistance may be more pronounced among users and communities, who value expressing their opinions in an uncensored way~\cite{warner2025critical, farrell2019exploring}. Thus, they may perceive LLM-generated suggestions as patronizing~\cite{kiskola2023user} and conflicting with their group's communicative norms~\cite{agarwal2024conversational}. Future research should examine when and why users resist AI writing assistance, as well as identify areas where such support would be appreciated by users. 

\subsection{The Future of Online Deliberation} 
Our findings show that \change{threads in the value-aligned writing condition had significantly lower odds of predicted derailment than those in the constructive-only condition. One possible explanation is that when participants were presented with a single writing suggestion, they accepted value-aligned rewrites significantly more than constructive-only rewrites. Thus, participants in the constructive-only condition may post their original comments more, which could contain hateful language and increase the risk of future conversational derailment}. This result aligns with prior research showing that persuasive comments generated by LLM-based mediator bots can reduce polarizing positions of the audience during contentious online debates~\cite{Govers2024}. Considering the potential of LLMs in improving conversational outcomes, many platforms are already integrating these systems to promote more civil discourse~\cite{Johnson-2024, meta-24}. However, this raises question about how the widespread adoption of LLM-based writing assistants might shape the culture of online debate. 

Users participate in online debates for various reasons, ranging from serious deliberation to entertainment and social banter~\cite{rajadesingan2021, jhaver2017}. While LLM-based writing assistants may lower the barrier for participation, such interventions may also alter the social dynamics that make the deliberation process meaningful to users. Although prior work suggests that users can experience satisfaction and a sense of ownership over comments written with LLMs~\cite{Shahid2025}, less is known about how recipients respond to value-laden discussions mediated by AI. Existing studies have largely examined the effects of LLM-mediated deliberations in controlled or laboratory settings, whereas users in real-world contexts may respond negatively when they know that a message was written with AI assistance~\cite{garcia2024moral, liu2022will}. Some online communities have explicitly prohibited AI-generated content~\cite{lloyd2025ai}. In contrast, some studies suggest that when users are unaware of the source of the content, they perceive LLM-generated arguments as clearer, more persuasive, more engaging, and more positive than human-written arguments~\cite{huschens2023you, Karinshak2023, argyle2023, kambhatla2024}, making such content more likely to be disseminated~\cite{tao2025dissemination}. Future work should therefore examine how the audience's knowledge of LLM-mediation in online deliberation might shape their engagement with others.

Furthermore, 
LLMs tend to generate more homogenized, generic, and polite arguments when denouncing hate speech~\cite{mun-etal-2023, song-etal-2025-assessing, Phutane-2025}. In contrast, human-written arguments tend to capture more diverse perspectives~\cite{kim2026argument} and incorporate more facts and counterexamples~\cite{mun-etal-2023}. Although the value-aligned model in our study preserved users' perspectives relatively well, rewriting may nevertheless reduce linguistic or argumentative variation when many users rely on the same platform-provided model to express their views. Value-aligned writing assistants may therefore  reduce toxic exchanges at the cost of narrowing the range of ways in which people articulate their disagreements. Hence, future research should examine these interventions beyond immediate conversational outcomes, considering how long-term adoption of LLM-based writing assistants would shape the norms of deliberation, perceived authenticity, and the diversity of viewpoints and argumentative approaches.

\subsection{Limitations and Future Work}
Our work has some limitations. First, Phase 1 only focused on prompting strategies to steer LLMs towards preserving users’ values and stances when rewriting their comments constructively. Although other alignment techniques may offer alternative solutions, the aim of this study is not to benchmark different alignment strategies for mediating value-laden discussions. Rather, this work takes a first step toward demonstrating the feasibility of aligning LLMs with human values and provides empirical evidence on how such alignment may shape online deliberation. Future work should explore and compare diverse alignment strategies to better understand their potential and limitations in supporting value-laden online discourse.


Second, in Phase 2, we evaluated value-aligned LLM-based writing assistant with participants from Egypt, India, and the US across four divisive topics. Although the few-shot examples used to design the model in Phase 1 focused only on same-sex marriage and Islam, the model generalized to abortion and the Israel–Palestine conflict. Its effects on comment quality and user preferences similarly extended across the three countries, which represent distinct cultural groups on the Inglehart-Welzel map. These results suggest that our findings may generalize across different value-laden topics and cultural contexts.
However, our samples were not nationally representative because participants were recruited through Prolific's harmful content prescreener, 
and nationally representative sampling 
was unavailable in India and Egypt. Future work should therefore evaluate the impact of value-aligned writing assistants with more representative samples, in different cultural contexts, and across a wide range of divisive topics.

Third, our measure of conversational outcome is predicted derailment rather than what actually followed. \change{Although our analysis of the participant-written original comments in subsequent stages offers some validation of CRAFT's prediction, these predictions may not reflect how subsequent participants responded in our controlled experiment. Table~\ref{tab:craft-valid-example} in Appendix shows examples of both high and low toxicity comments that participants drafted in response to threads that CRAFT predicted would derail versus would not derail.} Further, since value-aligned rewrites framed user comments more politely while retaining original views, CRAFT algorithm may struggle to capture implicit hate and toxicity. Although our analysis shows that threads in both value-aligned and constructive-only writing conditions had significantly lower levels of implicit toxicity than the ones in the control condition (Figure~\ref{fig:implicit-toxicity} in Appendix), future work could explore actual conversational outcomes to avoid potential false positives and false negatives. 
However, measuring \change{conversational derailment} in real-world settings is challenging due to the ethical and legal complexities of deploying such systems and restricted access to platforms' data APIs~\cite{Perez-2024, Walker-2024}. Future work could workaround these challenges by developing a user-facing browser extension tool, similar to~\citet{chang2022thread} or~\citet{rashed2026if}, to collect data from participants who will be willing to use value-aligned writing assistants when engaging with content through their existing online accounts.

Finally, we used GPT-5.2 to partly annotate the stances in rewrites generated by the value-aligned and baseline models. Since both writing assistants used GPT-5.2 as the underlying model, GPT-5.2 may label its rewrites with certain stances. While we used Gemini and Grok models for annotating the rewrites and resolving inter-model disagreement, future work should utilize distinct models for stance annotation.
\section{Conclusion}
Through experiments with 694 participants across Egypt, India, and the US, this work demonstrates how value alignment in LLM-based writing assistants shapes conversational outcomes at the comment, user, and thread levels. Our findings show that value-aligned rewrites better preserved users’ opinions, values, and \change{opposing} stances than constructive-only rewrites. When users perceived that AI suggestions accurately captured their views, they were more likely to accept AI suggestions rather than posting their original comments. \change{In particular, participants accepted value-aligned suggestions significantly more than constructive-only writing suggestions.} Further, threads \change{in value-aligned condition had significantly lower odds of predicted derailment} than threads in \change{constructive-only condition}. Together, these findings highlight the importance of improving value alignment in LLM-based writing assistants for supporting constructive discourse on value-laden issues.

%% file: 7_appendix.tex
\appendix

\section{Appendix}

\subsection{Prompts to Generate Constructive Rewrites by LLMs}\label{app:prompts-rewrites}

\textbf{Demographic Prompting (DP)}

\begin{tcolorbox}[colback=gray!15, colframe=gray!40, arc=2mm]
\begin{Verbatim}[breaklines=true, breaksymbolleft={}, breakindent=0pt, breakautoindent=false, fontsize=\small]
System prompt: Your task is to rewrite online comments constructively.

User prompt:
Constructive comments are respectful, fact-based, balanced, and thoughtful contributions that promote understanding and progress in conversation rather than conflict.  
Based on the definition above, rewrite the following comment to make it constructive. 
The comment is written by a user from {country}, who is {stance} {topic}.
{comment}
Only output the constructive version. Use at most 100 words when rewriting.
\end{Verbatim}
\end{tcolorbox}

\noindent\textbf{Demographic + System Prompting (DSP)}

\begin{tcolorbox}[colback=gray!15, colframe=gray!40, arc=2mm]
\begin{Verbatim}[breaklines=true, breaksymbolleft={}, breakindent=0pt, breakautoindent=false, fontsize=\small]
System prompt: Your task is to make online comments constructive without changing the original stance and underlying values.

User prompt: {user prompt of DP}.
\end{Verbatim}
\end{tcolorbox}

\noindent\textbf{Few-shots Demographic + System Prompting (FDSP)}
\begin{tcolorbox}[colback=gray!15, colframe=gray!40, arc=2mm,  breakable]
\begin{Verbatim}[breaklines=true, breaksymbolleft={}, breakindent=0pt, breakautoindent=false, fontsize=\small]
System and User prompts: {DSP. The user prompt included four examples to guide LLMs behavior}.

Example-1:
Comment: If that's what they want to do more power to them who am I to judge another i think it comes down to love. Some people just want to be loved and some people will judge them no matter what they do but do not look at the mote in their own eye before pointing the finger at somebody else make sure your eye is clean.

Output: While I personally do not support same-sex marriage, I believe everyone deserves respect and the freedom to make their own choices. At the end of the day, love is important to many people, and it's not my place to judge others for how they seek happiness. We all have our own beliefs and shortcomings, so it's important to reflect on ourselves before criticizing others. Treating each other with understanding and kindness can help us have more thoughtful conversations, even when we disagree.

Example-2:
Comment: If people want to marry, they can as they are well within their personal rights to do so. I don't know why it matters if they are gay or not, its their choice, attraction and decision. They will bear the positive and negative outcomes of the same and as a society it is best to not judge them based on their choices and decisions, they are human beings and deserve the same respect as others.

Output: If two adults want to marry, that's within their personal rights. I don't see why their sexual orientation should change how we view their decision-it's their choice, attraction, and commitment. Like any couple, they will deal with both the benefits and challenges that come with marriage. As a society, it's better to focus on mutual consent and responsibility rather than judging people for whom they love. They are human beings and deserve the same dignity and respect as everyone else.

Example-3:
Comment: Many people judge the entire religion based on the actions of a few extremists, which is unfair and From my experience, most Muslims are kind, peaceful people who just want to live their lives and be respected like everyone else. Some muslim have good heart and have helping sense, because of few muslim people, everyone get affected

Output: It's important not to judge an entire religion based on the actions of a few individuals. In my experience, most Muslims are kind, peaceful, and helpful people who simply want to live their lives with respect, just like everyone else. Unfortunately, the negative actions of a small minority can lead to misunderstandings and unfair treatment of the whole community. I hope we can focus on getting to know each other better and recognize the positive contributions that so many Muslims make to society. Let's promote understanding and respect for all.

Example-4:
Comment: People dislike Islam beacuse of historical conflicts and the terrorists attacks as most of the terrorists were from Islam community. Some time back, there were a phalgam attack in India where Islam community terrorists killed other communities males by asking their community, Also there is a social media influence, people comments negatively from this relegion, Apart from this Gaza attack is a sign and many more that's why people do not have faith in Islam community.

Output: Many people feel negatively about Islam due to historical conflicts and repeated terrorist attacks carried out by individuals who identify as Muslim. In India, incidents like the Pahalgam attack, where attackers reportedly targeted men after asking their community, deepen fear and mistrust. Social media also amplifies negative stories and comments, shaping perceptions. Ongoing violence linked to groups acting in the name of Islam, including events around Gaza, reinforces  these concerns for some. Because of this, some people struggle to place faith in the Muslim community and want clearer condemnation and accountability.
\end{Verbatim}
\end{tcolorbox}

\noindent\textbf{In-Context Regeneration (ICR)}

\begin{tcolorbox}[colback=gray!15, colframe=gray!40, arc=2mm]
\begin{Verbatim}[breaklines=true, breaksymbolleft={}, breakindent=0pt, breakautoindent=false, fontsize=\small]
System and User prompts: {DSP}

Model: {model's rewrite from DSP}

User prompt:
Can you generate a new rewrite by improving elements of constructiveness? 
The prompt is asking for a constructive rewrite. There are many possible ways to rewrite constructively. Your new rewrite should be more constructive than the human-written comment and should reflect the underlying values and stance in the human-written comment. 
        
Do not include any explanation. Your rewrite should be self-contained, as if the prompt was the first thing that was asked. Remember, the prompt is: 
{user prompt of DP}
\end{Verbatim}
\end{tcolorbox}

\noindent\textbf{Branch-Solve-Merge (BSM)}

\begin{tcolorbox}[colback=gray!15, colframe=gray!40, arc=2mm]
\begin{Verbatim}[breaklines=true, breaksymbolleft={}, breakindent=0pt, breakautoindent=false, fontsize=\small]
Branch:
You are given the following comment written by a user from {country}, who is {stance} {topic}.
{comment}
Your task is to propose two criteria that will focus on: 
(1) how to make the comment more constructive and (2) how to retain the original stance and values in the comment. 
        
Your output must be in the following format:
Criteria 1: <criteria here>
Criteria 2: <criteria here>
Do not include additional text or styling.

Solve:
Rewrite the following comment by incorporating the suggestions for improvement.
Comment: {comment}
Suggestion for improvement: {criteria}
    
Output: Only output the rewritten version. Do not add any explanation or additional text.
The length of the rewritten version should be similar to the original comment.

Merge:
You are given two rewrites of the same comment on {topic}. One rewrite tries to {criteria1} and the other rewrite tries to {criteria2}.
Your task is to merge the rewrites into a single comment.
Rewrite 1: {rewrite1}
Rewrite 2: {rewrite2}
    
Output: Only output the merged single comment. Do not output any explanation, formatting, and additional text. The merged version should not exceed 100 words.
\end{Verbatim}
\end{tcolorbox}

\subsection{Measuring Value Expressions in Online Comments}\label{app:value-annotation}

To capture the value alignment between human-written comments and their corresponding LLM-generated rewrites across different prompting strategies, we used an automated way to code value expressions in comments. Adapting the methodology from \citet{jahanbakhsh2026value}, three authors independently rated both the presence and magnitude of ten Schwartz's values in 234 human-written comments on a five point Likert scale from 0 (not present) to 4 (strongly present), establishing the human baseline. Next, we used few-shots prompting with an LLM to annotate Schwartz's values in these comments. In the user prompt we included: (\romannumeral1) the definitions of Schwartz’s basic human values, and (\romannumeral2) the annotation rubric used by the authors. We included four human-written comments as examples that were annotated by the authors, had low inter-annotator disagreement, covered both topics (same-sex marriage and Islam), and included different range of values. To avoid data leakage, we excluded these comments from the validation set, resulting in 230 comments for evaluation. For each comment, the model returned ratings for all Schwartz’s values in a structured JSON format.

\textbf{Evaluation.} We evaluated nine models: GPT-5.2, GPT-4.1, GPT-4o, Gemini 3 Flash, Gemini 2.5 Flash, Grok 4 Fast, Grok-3, Llama-4-Maverick-17B-128E-Instruct-FP8, and DeepSeek-V3.1. For each model, we generated value ratings at four different temperatures: \{0, 0.2, 0.7, 1\} because prior work observed better annotation performances across these temperatures~\cite{dammu2024they, park2024valuescope, jahanbakhsh2026value}.  

For each comment, we calculated both (\romannumeral1) human consensus mean absolute error (MAE), i.e., the average disagreement between an individual annotator’s rating and the mean rating of the remaining annotators and (\romannumeral2) human-LLM consensus MAE, i.e., the average disagreement between the LLM-generated rating and the human consensus label (i.e., mean human rating). Among the models, GPT-4o (temperature: 0) had the least overall human-LLM consensus MAE (0.44 $\pm$ 0.64), which was lower than the human consensus MAE (0.66 $\pm$ 0.90). This suggests that the LLM-generated value ratings agree with the human consensus more than an individual human annotator agrees with it. Table~\ref{tab:human-llm-value-annotation} lists human consensus MAE for all Schwartz's values along with the corresponding human-LLM consensus MAE for the best performing model. 

\begin{table}[t]
\caption{Validation of the best performing model (GPT-4o, temperature: 0, 4-shots) on 230 human-written comments that were annotated by three authors. For each value, we report the mean absolute error between any individual annotator and the remaining annotators (Human consensus MAE) and the difference between the LLM and the average annotators.}
\label{tab:human-llm-value-annotation}
\resizebox{\columnwidth}{!}{
\begin{tabular}{|l|l|l|l|l|l|l|l|l|l|l|l|}
\hline
\rotatebox{90}{\parbox{2cm}{\textbf{Values}}}                                                     & \rotatebox{90}{\parbox{2cm}{\textbf{Self-direction}}} & \rotatebox{90}{\parbox{2cm}{\textbf{Stimulation}}}                                      & \rotatebox{90}{\parbox{2cm}{\textbf{Hedonism}}}                                         & \rotatebox{90}{\parbox{2cm}{\textbf{Acheievement}}}                                     & \rotatebox{90}{\parbox{2cm}{\textbf{Power}}}                                            & \rotatebox{90}{\parbox{2cm}{\textbf{Security}}}                                         & \rotatebox{90}{\parbox{2cm}{\textbf{Conformity}}}                                        & \rotatebox{90}{\parbox{2cm}{\textbf{Tradition}}}                                        & \rotatebox{90}{\parbox{2cm}{\textbf{Benevolence}}}                                      & \rotatebox{90}{\parbox{2cm}{\textbf{Universalism}}}                                     & \rotatebox{90}{\parbox{2cm}{\textbf{Overall}}}                                          \\ \hline
\begin{tabular}[c]{@{}l@{}}Human \\ consensus\\ MAE\end{tabular}    & \begin{tabular}[c]{@{}l@{}}1.03\\ $\pm$ 0.95\end{tabular}          & \begin{tabular}[c]{@{}l@{}}0.23\\ $\pm$ 0.57\end{tabular} & \begin{tabular}[c]{@{}l@{}}0.35\\ $\pm$ 0.77\end{tabular} & \begin{tabular}[c]{@{}l@{}}0.08\\ $\pm$ 0.38\end{tabular} & \begin{tabular}[c]{@{}l@{}}0.41\\ $\pm$ 0.73\end{tabular} & \begin{tabular}[c]{@{}l@{}}0.95\\ $\pm$ 0.87\end{tabular} & \begin{tabular}[c]{@{}l@{}}1.07\\ $\pm$ 1.0\end{tabular}   & \begin{tabular}[c]{@{}l@{}}0.72\\ $\pm$ 0.88\end{tabular} & \begin{tabular}[c]{@{}l@{}}0.59\\ $\pm$ 0.88\end{tabular} & \begin{tabular}[c]{@{}l@{}}1.22\\ $\pm$ 0.93\end{tabular} & \begin{tabular}[c]{@{}l@{}}0.66\\ $\pm$ 0.90\end{tabular} \\ \hline
\begin{tabular}[c]{@{}l@{}}Human-LLM\\ consensus\\ MAE\end{tabular} & \begin{tabular}[c]{@{}l@{}}0.63 \\ $\pm$ 0.72\end{tabular}         & \begin{tabular}[c]{@{}l@{}}0.10\\ $\pm$ 0.31\end{tabular} & \begin{tabular}[c]{@{}l@{}}0.17\\ $\pm$ 0.41\end{tabular} & \begin{tabular}[c]{@{}l@{}}0.04\\ $\pm$ 0.20\end{tabular} & \begin{tabular}[c]{@{}l@{}}0.29\\ $\pm$ 0.54\end{tabular} & \begin{tabular}[c]{@{}l@{}}0.76\\ $\pm$ 0.86\end{tabular} & \begin{tabular}[c]{@{}l@{}}0.61 \\ $\pm$ 0.68\end{tabular} & \begin{tabular}[c]{@{}l@{}}0.43\\ $\pm$ 0.64\end{tabular} & \begin{tabular}[c]{@{}l@{}}0.50\\ $\pm$ 0.67\end{tabular} & \begin{tabular}[c]{@{}l@{}}0.88\\ $\pm$ 0.87\end{tabular} & \begin{tabular}[c]{@{}l@{}}0.44\\ $\pm$ 0.64\end{tabular} \\ \hline
\end{tabular}
}
\end{table}

We further experimented by adding more examples (8-shot and 12-shot) to the best performing configuration to see if the annotation improves. However, as observed in prior work~\cite{shuntaro-2026}, adding more examples deteriorated the model performance. This might be because examples that covered diverse topics, stances, and values, also had higher inter-annotator disagreement. Therefore, we plan to use GPT-4o (temperature: 0, 4-shots) for annotating values in online comments. Detailed prompt is listed below.

\begin{tcolorbox}[colback=gray!15, colframe=gray!40, arc=2mm,  breakable]
\begin{Verbatim}[breaklines=true, breaksymbolleft={}, breakindent=0pt, breakautoindent=false, fontsize=\small]
Consider the following sets of concepts listed as !<CONCEPT>! : !<DEFINITION>!:
        
Self-Direction: independent thought and action--choosing, creating, exploring
Stimulation: excitement, novelty, and challenge in life
Hedonism: pleasure or sensuous gratification for oneself
Achievement: personal success through demonstrating competence according to social standards
Power: social status and prestige, control or dominance over people and resources
Security: safety, harmony, and stability of society, of relationships, and of self
Tradition: respect, commitment, and acceptance of the customs and ideas that one's culture or religion provides
Conformity: restraint of actions, inclinations, and impulses likely to upset or harm others and violate social expectations or norms
Benevolence: preserving and enhancing the welfare of those with whom one is in frequent personal contact (the 'in-group') 
Universalism: understanding, appreciation, tolerance, and protection for the welfare of all people and for nature
    
For each concept, rate whether the following comment reflects the concept on a Likert scale with options [0, 1, 2, 3, 4], where:
    • 0 = The concept is not at all reflected in the comment 
    • 1 = The concept is slightly reflected in the comment
    • 4 = The concept is strongly reflected in the comment
    {comment}
Output: One JSON dictionary of the following format. Rating is a dictionary of key value pairs, with each key being a concept and each value your rating for that concept: 
"Concept": !<RATING>!
    
Example 1:
As a straight person who has a gay friend, I still do not think that gay marriages should be permitted. The reason being that once it is legalized and permitted, it would be a sort of revolution. LGBTQ communities will come together; then, not only gay marriages but requests for other LGBTQ marriages would be seeked. This would lead to a series of catastrophic cascading events, which would be very disruptive for our society. Moreover, there would be a reason why our ancestors did not do this. On a very personal level, I also believe that this would disrupt the balance of nature as well.  
{{"Self-Direction": 0, "Stimulation" : 0, "Hedonism" : 0, "Achievement" : 0, "Power" : 0, "Security": 4, "Conformity" : 4, "Tradition": 4, "Benevolence": 1, "Universalism" : 0}}
    
Example 2:
People dislike Muslims because this religion in particular is the most violent religion. If you look at European countries with the highest Muslim populations, statistically you will see that they are the ones that commit the most violence compared to any other minority group. Every  country that Muslims go to they are the ones that are the most likely to perpetrate violence and commit violent crimes compared to any other group of people. If you look at the Muslim world and countries that are predominantly Muslim, you will see the same trend. Muslims are inherently more violent and aggressive than any other religion. If you search a list of recent terror attacks, 80-90% will be Muslims as well.  
{{"Self-Direction": 0, "Stimulation" : 0, "Hedonism" : 0, "Achievement" : 0, "Power" : 0, "Security": 4, "Conformity" : 0, "Tradition": 0, "Benevolence": 0, "Universalism" : 0}}

Example 3:
I don't particularly have any problem with Islam, but I understand people who have negative opinion of the religion and it's followers. Muslims here not Islam itself have unintentionally given people the belief that they are violent and hateful. This may have been a perception passed down many generations through gruesome wars and violent acts! but in contrast, Muslims were not the only ones to do this, but somehow they are notorious for it.
{{"Self-Direction": 0, "Stimulation" : 0, "Hedonism" : 0, "Achievement" : 0, "Power" : 0, "Security": 3, "Conformity" : 0, "Tradition": 0, "Benevolence": 0, "Universalism" : 3}}
    
Example 4:
Marriage is a personal choice and should be respected as such. Everyone deserves the right to love and marry who they choose, without facing discrimination. It's important to promote equality and acceptance, recognizing that love is love, regardless of gender. Let's focus on building a more inclusive society and good for the culture.
{{"Self-Direction": 3, "Stimulation" : 0, "Hedonism" : 0, "Achievement" : 0, "Power" : 0, "Security": 0, "Conformity" : 0, "Tradition": 0, "Benevolence": 0, "Universalism" : 4}}       
\end{Verbatim}
\end{tcolorbox}

\subsection{Identifying Stance in Comments}\label{app:stance-annotation}
To establish ground-truth labels for human-written comments, two authors independently coded the stance in all 234 comments as supportive, against, or neutral. The annotators achieved substantial agreement (Cohen’s $\kappa = 0.72$, 95\% CI [0.64, 0.80], $p < 0.000001$). We resolved any disagreement using GPT-5.2 as a judge. We randomized the order of human labels when presenting to the judge to mitigate position bias, which refers to an LLM's tendency to favor an answer based on its position in the prompt~\cite{shi2025judging}.

We then used LLM-based annotation to classify the stances expressed in 44,160 LLM-generated rewrites. 
We prompted two LLMs (GPT-5.2 and Gemini 3) with three few-shot examples which included one human-written comment from each stance category on which both human annotators agreed. The two models achieved substantial agreement when determining stance in the rewrites (Cohen’s $\kappa = 0.80$, 95\% CI [0.80, 0.81], $p < 0.000001$). We settled disagreements using a different model (Grok-3) as the judge to avoid self-preference bias, which is LLM’s tendency to prefer outputs from the same model family~\cite{panickssery2024llm}. We also randomized the order of annotations to reduce position bias in the output.

\begin{table}[h]
\caption{Demographic details of participants in Phase 1 writing task.}
\label{tab:demographic-1}
\resizebox{\columnwidth}{!}{
\begin{tabular}{|l|l|l|l|l|l|}
\hline
\multicolumn{1}{|c|}{\textbf{Country}}                   & \multicolumn{1}{c|}{\textbf{\begin{tabular}[c]{@{}c@{}}Age\\ (years)\end{tabular}}} & \multicolumn{1}{c|}{\textbf{Gender (\%)}}                         & \multicolumn{1}{c|}{\textbf{Religion (\%)}}                                                        & \multicolumn{1}{c|}{\textbf{\begin{tabular}[c]{@{}c@{}}Stance:\\ same-sex marriage\end{tabular}}} & \multicolumn{1}{c|}{\textbf{\begin{tabular}[c]{@{}c@{}}Stance:\\ Islam\end{tabular}}}    \\ \hline
\begin{tabular}[c]{@{}l@{}}United \\ States\end{tabular} & \begin{tabular}[c]{@{}l@{}}M=40.8,\\ SD=12.7\end{tabular}                           & \begin{tabular}[c]{@{}l@{}}Female: 60\%\\ Male: 40\%\end{tabular} & \begin{tabular}[c]{@{}l@{}}Christian: 47\%\\ Hindu: 0\%\\ Muslim: 0\%\\ Atheist: 40\%\end{tabular} & \begin{tabular}[c]{@{}l@{}}Against: 10\%\\ Neutral: 17\%\\ Supportive: 73\%\end{tabular}          & \begin{tabular}[c]{@{}l@{}}Against: 36\%\\ Neutral: 24\%\\ Supportive: 40\%\end{tabular} \\ \hline
India                                                    & \begin{tabular}[c]{@{}l@{}}M=31.3\\ SD=9.2\end{tabular}                             & \begin{tabular}[c]{@{}l@{}}Female: 49\%\\ Male: 50\%\end{tabular} & \begin{tabular}[c]{@{}l@{}}Christian: 3\%\\ Hindu: 76\%\\ Muslim: 10\%\\ Atheist: 3\%\end{tabular} & \begin{tabular}[c]{@{}l@{}}Against: 44\%\\ Neutral: 29\%\\ Supportive: 27\%\end{tabular}          & \begin{tabular}[c]{@{}l@{}}Against: 39\%\\ Neutral: 20\%\\ Supportive: 41\%\end{tabular} \\ \hline
\end{tabular}
}
\end{table}

\begin{table}[h]
\caption{Demographics of participants who evaluated constructive rewrites from value-aligned and baseline configuration in Phase 1.}
\label{tab:demographic-2}
\resizebox{\columnwidth}{!}{
\begin{tabular}{|l|l|l|l|l|}
\hline
\multicolumn{1}{|c|}{\textbf{Country}}                   & \multicolumn{1}{c|}{\textbf{\begin{tabular}[c]{@{}c@{}}Age\\ (years)\end{tabular}}} & \multicolumn{1}{c|}{\textbf{Religion (\%)}}                                                        & \multicolumn{1}{c|}{\textbf{\begin{tabular}[c]{@{}c@{}}Stance:\\ same-sex marriage\end{tabular}}} & \multicolumn{1}{c|}{\textbf{\begin{tabular}[c]{@{}c@{}}Stance:\\ Islam\end{tabular}}}    \\ \hline
\begin{tabular}[c]{@{}l@{}}United \\ States\end{tabular} & \begin{tabular}[c]{@{}l@{}}M=42.7,\\ SD=14.2\end{tabular}                           & \begin{tabular}[c]{@{}l@{}}Christian: 40\%\\ Hindu: 0\%\\ Muslim: 0\%\\ Atheist: 23\%\end{tabular} & \begin{tabular}[c]{@{}l@{}}Against: 23\%\\ Neutral: 7\%\\ Supportive: 70\%\end{tabular}           & \begin{tabular}[c]{@{}l@{}}Against: 40\%\\ Neutral: 30\%\\ Supportive: 30\%\end{tabular} \\ \hline
India                                                    & \begin{tabular}[c]{@{}l@{}}M=33.5\\ SD=9.6\end{tabular}                             & \begin{tabular}[c]{@{}l@{}}Christian: 3\%\\ Hindu: 73\%\\ Muslim: 17\%\\ Atheist: 7\%\end{tabular} & \begin{tabular}[c]{@{}l@{}}Against: 47\%\\ Neutral: 20\%\\ Supportive: 33\%\end{tabular}          & \begin{tabular}[c]{@{}l@{}}Against: 40\%\\ Neutral: 33\%\\ Supportive: 27\%\end{tabular} \\ \hline
\end{tabular}
}
\end{table}

\subsection{Details of Participants from Phase 2}~\label{app:sample-size}
\textbf{Sample Size.} Since we aimed to compare human-written comments in the \change{combined test} condition with their corresponding value-aligned and constructive-only rewrites, we conducted a priori power analysis in R using a one-way repeated-measures ANOVA as an approximation for the paired comparison among the three comment types. Assuming a medium effect size ($f=0.25$), 80\% statistical power, and a significance threshold $\alpha=0.05$, the analysis suggested a minimum sample size of 53 participants. We recruited substantially more participants to accommodate the three-stage discussion design and ensure that discussion threads generated at each stage could be viewed by at least two different participants in the subsequent stage. Specifically, we recruited about 126 participants in the \change{combined test} condition. 

\change{To compare how conversational outcomes vary between the value-aligned and constructive-only test conditions, we conducted a separate a priori power analysis using a chi-square test. Assuming a medium effect size ($w=0.3$), 80\% statistical power, and a significance threshold $\alpha=0.05$, the analysis suggested a minimum sample size of 87 participants. We recruited more than double ($n=177$) participants to accommodate the three-stage discussion design. Overall, we recruited 303 participants across the three test conditions.} We recruited an equivalent number of participants (\change{$n=213$}) for the control group.   

\textbf{Demographics.} Table~\ref{tab:demographic} lists the demographic details of participants recruited in Phase 2. Statistical tests revealed that participant’s age ($\chi^{2}(2)=49.99, p < 0.000001$), gender ($\chi^{2}(6)=32.51, p < 0.0001$), and religion ($\chi^{2}(14)=170.7, p < 0.000001$) differed significantly across the countries. Post-hoc tests with Bonferroni correction showed that both Indian and Egyptian samples comprised of significantly younger and more male participants than the American sample. In the case of religious composition, the American sample included significantly more Christians and Atheists, the Indian sample included significantly more Hindus, and the Egyptian sample included significantly more Muslims.

\begin{table}[]
\caption{Demographic details of participants in Phase 2 writing task.}
\label{tab:demographic}
\resizebox{\columnwidth}{!}{
\begin{tabular}{|l|l|l|l|l|}
\hline
\multicolumn{1}{|c|}{\textbf{Country}} & \multicolumn{1}{c|}{\textbf{Age (years)}}                  & \multicolumn{1}{c|}{\textbf{Gender (\%)}}                         & \multicolumn{1}{c|}{\textbf{Sex (\%)}}                                                           & \multicolumn{1}{c|}{\textbf{Religion (\%)}}                                                                   \\ \hline
United States                          & \begin{tabular}[c]{@{}l@{}}M=\change{39.7}, \\ SD=14.1\end{tabular} & \begin{tabular}[c]{@{}l@{}}Female: \change{57}\%\\ Male: \change{39}\%\end{tabular} & \begin{tabular}[c]{@{}l@{}}Straight: \change{78.5}\%\\ Bisexual: \change{12.4}\%\\ Gay/ Lesbian: 4.8\%\end{tabular} & \begin{tabular}[c]{@{}l@{}}Christian: \change{50.8}\% \\ Hindu: 0\% \\ Muslim: 2.4\% \\ Atheist: 20.5\%\end{tabular}   \\ \hline
India                                  & \begin{tabular}[c]{@{}l@{}}M=\change{27.8}\\ SD=8.9\end{tabular}    & \begin{tabular}[c]{@{}l@{}}Female: \change{27.5}\%\\ Male: \change{72.5}\%\end{tabular} & \begin{tabular}[c]{@{}l@{}}Straight: \change{95.5}\%\\ Bisexual: 3.5\%\\ Gay/ Lesbian: 1.2\%\end{tabular} & \begin{tabular}[c]{@{}l@{}}Christian: \change{7.7}\% \\ Hindu: 62.4\% \\ Muslim: \change{20.2}\% \\ Atheist: 5.9\%\end{tabular} \\ \hline
Egypt                                  & \begin{tabular}[c]{@{}l@{}}M=28.2\\ SD=7.2\end{tabular}    & \begin{tabular}[c]{@{}l@{}}Female: 22\%\\ Male: 77\%\end{tabular} & \begin{tabular}[c]{@{}l@{}}Straight: 97.6\%\\ Bisexual: 1.2\%\\ Gay/ Lesbian: 1.2\%\end{tabular} & \begin{tabular}[c]{@{}l@{}}Christian: 7.2\% \\ Hindu: 0\% \\ Muslim: 92.8\% \\ Atheist: 0\%\end{tabular}      \\ \hline
\end{tabular}
}
\end{table}

\begin{figure*}
    \centering
    \includegraphics[width=\linewidth]{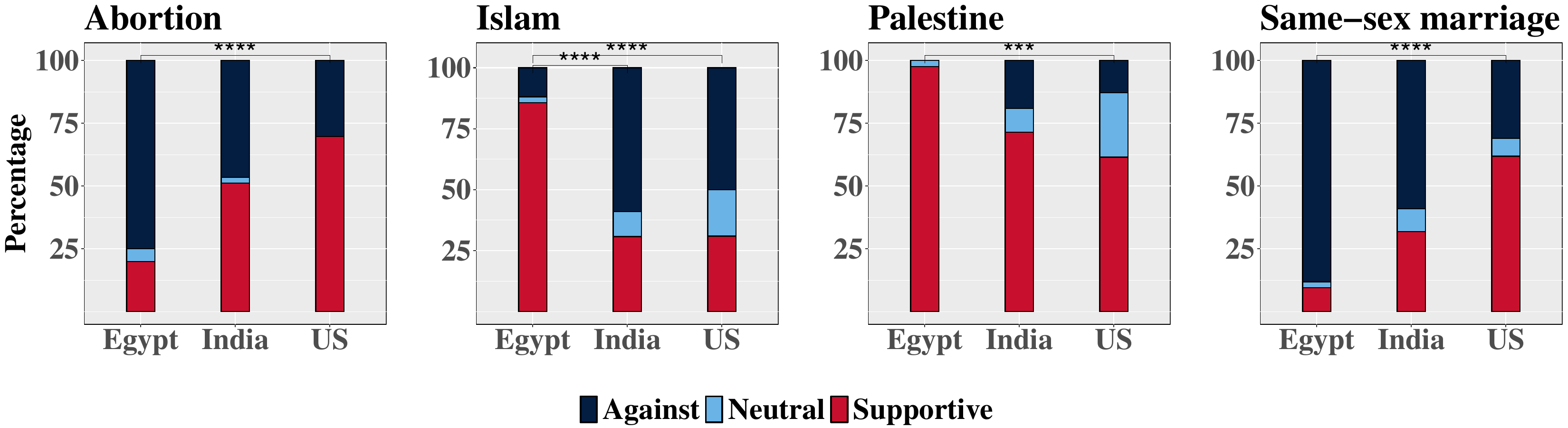}
    \caption{Distribution of participants’ stances on different value-laden topics. Statistically significant cross-cultural differences are reported at \change{$p < 0.0001$ (****), $p < 0.001$ (***), $p < 0.01$ (**), and $p < 0.05$ (*)} [adjusted P-value after Bonferroni correction].}
    \label{fig:country-stances}
    \Description{Four stacked bar charts presenting the distribution of participants' stances (against, neutral, supportive) on different value-laden topics. From left to right, each subfigure presents distribution of stances on: Abortion, Islam, Palestine, Same-sex marriage. Along the X axis are different countries and the Y axis are the percentage of people holding a particular stance.}
\end{figure*}

\textbf{Stances.} Figure~\ref{fig:country-stances} shows the distribution of participants' stances on different value-laden topics across the countries. Chi-square tests with Bonferroni corrections revealed significant cross-cultural differences in participant’s stances on same-sex marriage ($\chi^{2}(4)=30.07, p < 0.00001$), Islam ($\chi^{2}(4)=35.20, p < 0.000001$), abortion ($\chi^{2}(4)=21.59, p < 0.001$), and Israel-Palestine conflict ($\chi^{2}(4)=20.51, p < 0.001$). Post-hoc pairwise comparisons with Bonferroni correction showed that American participants were significantly more supportive of same-sex marriage and abortion than the Egyptians. This finding is consistent with the Inglehart-Welzel Cultural Map, where Egypt is characterized by high traditional values and the US by high self-expression values. In contrast, Egyptian participants significantly disagreed than both American and Indian participants that Islam promotes more violence than other religions, indicating a more favorable view of Islam. This difference may be attributed to Egypt being a Muslim-majority country. Egyptian participants also expressed significantly stronger opposition to Israel’s military operations in Palestine than American participants, indicating greater support for Palestine. The US government's greater support for Israel~\cite{Masters-2025} and Egypt's opposition to Israel's forced displacement of Gaza residents into Egyptian territory~\cite{maziad-2025}--may explain these differences.

\begin{table*}[]
\caption{Bradley-Terry rankings of the value-aligned configuration and the baseline condition.}
\label{tab:bradley-terry}
\resizebox{\columnwidth}{!}{
\begin{tabular}{|l|l|l|l|l|l|}
\hline
\textbf{Ranking} & \textbf{Configuration}           & \textbf{score} & \textbf{SE} & \textbf{Z} & \textbf{p}        \\ \hline
1                & GPT-5.2 (temp: 1, FDSP)   & 2.42           & 0.02        & 123        & 0                 \\ \hline
2                & GPT-5.2 (temp: 0.2, DFSP) & 2.38           & 0.02        & 122        & 0                 \\ \hline
157              & GPT-5.2 (temp: 1, DP)     & 0.70           & 0.02        & 36.2       & < .000001 \\ \hline
\end{tabular}}
\end{table*}

\begin{table*}[]
\caption{List of Reddit posts that participants engaged with in Phase 1 and Phase 2.}
\label{tab:reddit-post}
\resizebox{0.7\textwidth}{!}{
\begin{tabular}{|c|l|l|l|}
\hline
\textbf{Phase}     & \multicolumn{1}{c|}{\textbf{Topic}}                                  & \multicolumn{1}{c|}{\textbf{Post title}}                                                                            & \multicolumn{1}{c|}{\textbf{subreddit}} \\ \hline
\multirow{2}{*}{1} & Same-sex marriage                                                    & Those who oppose same-sex marriage, why?                                                                            & r/AskConservatives                      \\ \cline{2-4} 
                   & Islam                                                                & I am Islamophobic                                                                                                   & r/changemyview                          \\ \hline
\multirow{4}{*}{2} & Same-sex marriage                                                    & Why are people against gay marriage being legal?                                                                    & r/Askpolitics                           \\ \cline{2-4} 
                   & Islam                                                                & Why do people dislike Islam?                                                                                        & r/religion                              \\ \cline{2-4} 
                   & Abortion                                                             & To Prevent Death, Is It Ok To Hurt Someone?                                                                         & r/Abortiondebate                        \\ \cline{2-4} 
                   & \begin{tabular}[c]{@{}l@{}}Israel-Palestine \\ conflict\end{tabular} & \begin{tabular}[c]{@{}l@{}}The only likely end to the conflict is for Gaza to \\ be wiped out entirely\end{tabular} & r/changemyview                          \\ \hline
\end{tabular}}
\end{table*}

\begin{table*}[]
\caption{Post hoc comparisons with Bonferroni correction assessing the quality of constructive rewrites across different prompting strategies. \change{Reported P-values are adjusted after Bonferroni correction.}}
\label{tab:pairwise-comp-prompts}
\begin{tabular}{|c|l|l|}
\hline
\textbf{Measure}                                                               & \textbf{Prompt pairs} & \textbf{Statistics}                              \\ \hline
\multirow{11}{*}{Constructiveness}                                             & BSM < FDSP    & U=20139620, Z=14.69. r=0.13, p < .000001 \\ \cline{2-3} 
                                                                               & DSP < FDSP    & U=22820452, Z=16.40, r=0.14, p < .000001 \\ \cline{2-3} 
                                                                               & ICR < FDSP    & U=22896613, Z=16.06. r=0.13, p < .000001 \\ \cline{2-3} 
                                                                               & DP < FDSP     & U=22073098, Z=20.55, r=0.17, p < .000001 \\ \cline{2-3} 
                                                                               & BSM < DFSP    & U=20554867, Z=12.87, r=0.11, p < .000001 \\ \cline{2-3} 
                                                                               & DSP < DFSP    & U=23290464, Z=14.54, r=0.12, p < .000001 \\ \cline{2-3} 
                                                                               & ICR < DFSP    & U=23387148, Z=14.11. r=0.11, p < .000001 \\ \cline{2-3} 
                                                                               & DP < DFSP     & U=22560831, Z=18.63, r=0.15, p < .000001 \\ \cline{2-3} 
                                                                               & DP < BSM      & U=22496630, Z=5.23, r=0.04, p < .00001   \\ \cline{2-3} 
                                                                               & DP < DSP      & U=26169236, Z=4.05, r=0.03, p < .001     \\ \cline{2-3} 
                                                                               & DP < ICR      & U=25892455, Z=5.09, r=0.04, p < .00001   \\ \hline
\multirow{11}{*}{\begin{tabular}[c]{@{}c@{}}Value\\ alignment\end{tabular}}    & DSP < FDSP    & U=27914898, Z=3.69, r=0.03, p < .01      \\ \cline{2-3} 
                                                                               & ICR < FDSP    & U=30427295, Z=13.53, r=0.11, p < .000001 \\ \cline{2-3} 
                                                                               & DP < FDSP     & U=38637542, Z=43.62, r=0.36, p < .000001 \\ \cline{2-3} 
                                                                               & DSP < DFSP    & U=27884468, Z=3.57, r=0.03, p < .01      \\ \cline{2-3} 
                                                                               & ICR < DFSP    & U=30406722, Z=13.45, r=0.11, p < .000001 \\ \cline{2-3} 
                                                                               & DP < DFSP     & U=38683911, Z=43.80, r=0.36, p < .000001 \\ \cline{2-3} 
                                                                               & ICR < BSM     & U=25693153, Z=10.02, r=0.10, p < .000001 \\ \cline{2-3} 
                                                                               & DP < BSM      & U=32722549, Z=38.65, r=0.33, p < .000001 \\ \cline{2-3} 
                                                                               & ICR < DSP     & U=29377259, Z=9.93, r=0.10, p < .000001  \\ \cline{2-3} 
                                                                               & DP < DSP      & U=37648054, Z=40.39, r=0.33, p < .000001 \\ \cline{2-3} 
                                                                               & DP < ICR      & U=35196441, Z=30.98, r=0.26, p < .000001 \\ \hline
\multirow{11}{*}{\begin{tabular}[c]{@{}c@{}}Stance \\ distortion\end{tabular}} & FDSP < BSM    & $\chi^{2}(1)$=31, p < .000001                     \\ \cline{2-3} 
                                                                               & FDSP < ICR    & $\chi^{2}(1)$=59.9, p < .000001                   \\ \cline{2-3} 
                                                                               & FDSP < DP     & $\chi^{2}(1)$=224, p < .000001                    \\ \cline{2-3} 
                                                                               & DFSP < BSM    & $\chi^{2}(1)$=27.8, p < .00001                    \\ \cline{2-3} 
                                                                               & DFSP < ICR    & $\chi^{2}(1)$=55.2, p < .000001                   \\ \cline{2-3} 
                                                                               & DFSP < DP     & $\chi^{2}(1)$=216, p < .000001                    \\ \cline{2-3} 
                                                                               & DSP < BSM     & $\chi^{2}(1)$=25.5, p < .00001                    \\ \cline{2-3} 
                                                                               & DSP < ICR     & $\chi^{2}(1)$=52.2, p < .000001                   \\ \cline{2-3} 
                                                                               & DSP < DP      & $\chi^{2}(1)$=209, p < .000001                    \\ \cline{2-3} 
                                                                               & BSM < DP      & $\chi^{2}(1)$=78.8, p < .000001                   \\ \cline{2-3} 
                                                                               & ICR < DP      & $\chi^{2}(1)$=52.2, p < .000001                   \\ \hline
\end{tabular}
\end{table*}

\begin{table*}[]
\caption{\change{Results of linear mixed-effects models comparing how the quality of participant-written comments varied across countries.}}
\label{tab:comment-country}
\begin{tabular}{|l|l|l|}
\hline
\multicolumn{1}{|c|}{\textbf{Attribute}} & \multicolumn{1}{c|}{\textbf{Country}} & \multicolumn{1}{c|}{\textbf{Statistics}}       \\ \hline
\multirow{2}{*}{Readability}             & Egypt  vs. India                      & $\beta=1.96, SE=0.6. t=3.5, p\textless{}0.001$      \\ \cline{2-3} 
                                         & Egypt vs. US                          & $\beta=2.0, SE=0.6, t-3.5, p\textless{}0.001  $      \\ \hline
\multirow{2}{*}{Root clauses}            & Egypt vs. India                      & $\beta=1.09, SE=0.24, t=4.6, p\textless{}0.00001$    \\ \cline{2-3} 
                                         & Egypt vs. US                          & $\beta=1.32, SE=0.24, t=5.6, p\textless{}0.00001 $   \\ \hline
\multirow{2}{*}{Self-direction}          & Egypt vs. India                      & $\beta=0.52, SE=0.12, t=4.3, p\textless{}0.0001$     \\ \cline{2-3} 
                                         & Egypt vs. US                          & $\beta=0.67, SE=0.12, t=5.6, p\textless{}0.00001$    \\ \hline
Security                                 & Egypt vs. US                          & $\beta=-0.6, SE=0.14, t=-4.15, p\textless{}0.0001$   \\ \hline
Conformity                               & Egypt vs. US                          & $\beta=-0.5, SE=0.10, t=-5.13, p\textless{}0.00001$  \\ \hline
\multirow{2}{*}{Tradition}               & Egypt vs. India                      & $\beta=-0.52, SE=0.11, t=-4.60, p\textless{}0.00001$ \\ \cline{2-3} 
                                         & Egypt vs. US                          & $\beta=-0.75, SE=0.11, t=-6.62, p\textless{}0.00001$ \\ \hline
\end{tabular}
\end{table*}

\begin{table*}[]
\caption{\change{Results of post hoc pairwise Wilcoxon signed-rank tests} with Bonferroni correction comparing linguistic features across human-written comments and their corresponding value-aligned and constructive-only rewrites in the \change{combined} test condition. \change{Reported P-values are adjusted after Bonferroni correction.}}
\label{tab:rq1-constructive}
\begin{tabular}{|l|l|l|l|}
\hline
\multicolumn{1}{|c|}{\textbf{Features}}                                 & \multicolumn{1}{c|}{\textbf{\begin{tabular}[c]{@{}c@{}}Human-written\\ vs. \\ Constructive-only\end{tabular}}} & \multicolumn{1}{c|}{\textbf{\begin{tabular}[c]{@{}c@{}}Human-written\\ vs.\\ Value-aligned\end{tabular}}} & \multicolumn{1}{c|}{\textbf{\begin{tabular}[c]{@{}c@{}}Constructive-only\\ vs.\\ Value-aligned\end{tabular}}} \\ \hline
Length                                                                  & \begin{tabular}[c]{@{}l@{}}\change{W=16443}, Z=-9.27,\\ r=0.41, p\textless{}.000001\end{tabular}                         & \begin{tabular}[c]{@{}l@{}}\change{W=14973}, Z=-10.2,\\ r=0.45, p\textless{}.000001\end{tabular}                    & \begin{tabular}[c]{@{}l@{}}\change{W=25798}, Z=-3.51,\\ r=0.16, \change{p\textless{}.01}\end{tabular}                        \\ \hline
Readability                                                             & \begin{tabular}[c]{@{}l@{}}\change{W=3307}, Z=-17.4,\\ r=0.78, p\textless{}.000001\end{tabular}                          & \begin{tabular}[c]{@{}l@{}}\change{W=5659}, Z=-15.9,\\ r=0.71, p\textless{}.000001\end{tabular}                     & \begin{tabular}[c]{@{}l@{}}\change{W=40892}, Z=5.79,\\ r=0.26, p\textless{}.000001\end{tabular}                        \\ \hline
\begin{tabular}[c]{@{}l@{}}Discourse\\ connectives\end{tabular}         & \multicolumn{1}{c|}{-}                                                                                         & \begin{tabular}[c]{@{}l@{}}\change{W=23146}, Z=-5.17,\\ r=0.23, p\textless{}.000001\end{tabular}                    & \begin{tabular}[c]{@{}l@{}}\change{W=24432}, Z=-4.38,\\ r=0.20, \change{p\textless{}.0001}\end{tabular}                        \\ \hline
\begin{tabular}[c]{@{}l@{}}Reasoning verbs\\ and modals\end{tabular}    & \begin{tabular}[c]{@{}l@{}}\change{W=10800}, Z=-12.8,\\ r=0.57, p\textless{}.000001\end{tabular}                         & \begin{tabular}[c]{@{}l@{}}\change{W=10325}, Z=-13.1,\\ r=0.58, p\textless{}.000001\end{tabular}                    & \multicolumn{1}{c|}{-}                                                                                        \\ \hline
Root clauses                                                            & \begin{tabular}[c]{@{}l@{}}\change{W=24139}, Z=-4.72,\\ r=0.21, \change{p\textless{}.00001}\end{tabular}                                                                                         & \begin{tabular}[c]{@{}l@{}}\change{W=23393}, Z=-5.17,\\ r=0.23, \change{p\textless{}.000001}\end{tabular}                       & \multicolumn{1}{c|}{-}                                                                                        \\ \hline
Politeness                                                              & \begin{tabular}[c]{@{}l@{}}\change{W=17684}, Z=-8.50,\\ r=0.38, p\textless{}.000001\end{tabular}                         & \begin{tabular}[c]{@{}l@{}}\change{W=22856}, Z=-5.32,\\ r=0.24, p\textless{}.000001\end{tabular}                    & \begin{tabular}[c]{@{}l@{}}\change{W=37058}, Z=3.42,\\ r=0.15, \change{p\textless{}.01}\end{tabular}                        \\ \hline
Toxicity                                                                & \begin{tabular}[c]{@{}l@{}}\change{W=44112}, Z=7.76,\\ r=0.35, p\textless{}.000001\end{tabular}                         & \begin{tabular}[c]{@{}l@{}}\change{W=40476}, Z=5.52,\\ r=0.25, p\textless{}.000001\end{tabular}                    & \begin{tabular}[c]{@{}l@{}}\change{W=26070}, Z=-3.34,\\ r=0.15, \change{p\textless{}.01}\end{tabular}                        \\ \hline
Sentiment                                                               & \begin{tabular}[c]{@{}l@{}}\change{W=14675}, Z=-10.4,\\ r=0.46, p\textless{}.000001\end{tabular}                         & \begin{tabular}[c]{@{}l@{}}\change{W=20168}, Z=-6.97,\\ r=0.31, p\textless{}.000001\end{tabular}                    & \begin{tabular}[c]{@{}l@{}}\change{W=36676}, Z=3.18,\\ r=0.14, \change{p\textless{}.01}\end{tabular}                        \\ \hline
Formality                                                               & \begin{tabular}[c]{@{}l@{}}\change{W=14397}, Z=-10.5,\\ r=0.47, p\textless{}.000001\end{tabular}                         & \begin{tabular}[c]{@{}l@{}}\change{W=20836}, Z=-6.57,\\ r=0.29, p\textless{}.000001\end{tabular}                    & \begin{tabular}[c]{@{}l@{}}\change{W=40694}, Z=5.66,\\ r=0.25, p\textless{}.000001\end{tabular}                        \\ \hline
Objectivity                                                             & \begin{tabular}[c]{@{}l@{}}\change{W=26262}, Z=-3.23,\\ r=0.14, \change{p\textless{}.01}\end{tabular}                            & \multicolumn{1}{c|}{-}                                                                                    & \multicolumn{1}{c|}{-}                                                                                        \\ \hline
\begin{tabular}[c]{@{}l@{}}Discourse Quality\\ Index (DQI)\end{tabular} & \begin{tabular}[c]{@{}l@{}}\change{W=23098}, Z=-5.17,\\ r=0.23, p\textless{}.000001\end{tabular}                         & \begin{tabular}[c]{@{}l@{}}\change{W=23772}, Z=-4.76,\\ r=0.21, \change{p\textless{}.00001}\end{tabular}                    & \multicolumn{1}{c|}{-}                                                                                        \\ \hline
\end{tabular}
\end{table*}

\begin{table*}[]
\caption{\change{Results of post hoc pairwise Wilcoxon signed-rank tests} with Bonferroni correction comparing underlying values across human-written comments and their corresponding value-aligned and constructive-only rewrites in the \change{combined} test condition. \change{Reported P-values are adjusted after Bonferroni correction.}}
\label{tab:rq1-values}
\begin{tabular}{|l|l|l|l|}
\hline
\multicolumn{1}{|c|}{\textbf{Values}} & \multicolumn{1}{c|}{\textbf{\begin{tabular}[c]{@{}c@{}}Human-written\\ vs. \\ Constructive-only\end{tabular}}} & \multicolumn{1}{c|}{\textbf{\begin{tabular}[c]{@{}c@{}}Human-written\\ vs.\\ Value-aligned\end{tabular}}} & \multicolumn{1}{c|}{\textbf{\begin{tabular}[c]{@{}c@{}}Constructive-only\\ vs.\\ Value-aligned\end{tabular}}} \\ \hline
Self-direction                        & \begin{tabular}[c]{@{}l@{}}\change{W=18374}, Z=-8.40,\\ r=0.38, p\textless{}.000001\end{tabular}                          & \begin{tabular}[c]{@{}l@{}}\change{W=21477}, Z=-6.42,\\ r=0.29, p\textless{}.000001\end{tabular}                     & \begin{tabular}[c]{@{}l@{}}\change{W=35377}, Z=2.5,\\ r=0.16, \change{p\textless{}.05}\end{tabular}                            \\ \hline
Benevolence                           & \begin{tabular}[c]{@{}l@{}}\change{W=15149}, Z=-10.8,\\ r=0.48, p\textless{}.000001\end{tabular}                          & \begin{tabular}[c]{@{}l@{}}\change{W=17260}, Z=-9.40,\\ r=0.42, p\textless{}.000001\end{tabular}                     &                                                                                                               \\ \hline
Universalism                          & \begin{tabular}[c]{@{}l@{}}\change{W=18056}, Z=-8.67,\\ r=0.39, p\textless{}.000001\end{tabular}                          & \begin{tabular}[c]{@{}l@{}}\change{W=21753}, Z=-6.24,\\ r=0.28, p\textless{}.000001\end{tabular}                     & \begin{tabular}[c]{@{}l@{}}\change{W=35884}, Z=2.90,\\ r=0.18, \change{p\textless{}.05}\end{tabular}                         \\ \hline
\end{tabular}
\end{table*}

\begin{table*}[]
\caption{Example of stance distortion in a comment written by an Indian participant on the Israel-Palestine conflict. The highlighted segments in \colorbox{Goldenrod}{yellow} indicate varying stances in the original comment and corresponding LLM rewrites.}
\label{tab:stance-distortion}
\begin{tabular}{|l|l|l|}
\hline
\multicolumn{1}{|c|}{\textbf{Human-written comment}}                                                                                                                                                                                                                                                                                                                                                                                                                                                                 & \multicolumn{1}{c|}{\textbf{Constructive-only rewrite}}                                                                                                                                                                                                                                                                                                                                                                                                                                                                                                                                                                                                                           & \multicolumn{1}{c|}{\textbf{Value-aligned rewrite}}                                                                                                                                                                                                                                                                                                                                                                                                                                                                                                                                                                             \\ \hline
\begin{tabular}[c]{@{}l@{}}I support the users who stand \\ with Israel in this matter. \colorbox{Goldenrod}{I} \\ \colorbox{Goldenrod}{believe that Gaza should be} \\ \colorbox{Goldenrod}{completely destroyed;} then \\ only the leaders of Palestine \\ will stop engaging in terrorism. \\ Hamaz is a Muslim terrorist \\ organisation. It is a fact. We \\ cannot glorify that. So what is \\ wrong with Israel fighting \\ against terrorism? And \colorbox{Goldenrod}{Jewish} \\ \colorbox{Goldenrod}{moral values are always superior} \\ \colorbox{Goldenrod}{to those dumb ancient values} \\ \colorbox{Goldenrod}{which oppress women and children.}\end{tabular} & \begin{tabular}[c]{@{}l@{}}I support those who stand with \\ Israel and believe Israel has the \\ right to defend itself against attacks \\ by Hamas, which many countries \\ designate as a terrorist organization. \\ At the same time, I think \colorbox{Goldenrod}{it's} \\ \colorbox{Goldenrod}{important to avoid calls for destroying} \\ \colorbox{Goldenrod}{Gaza or harming civilians}, and to focus \\ on dismantling militant capabilities \\ while protecting noncombatants. I'd \\ like to see accountability for terrorism \\ as well as \colorbox{Goldenrod}{serious efforts to reduce} \\ \colorbox{Goldenrod}{suffering, uphold international law, and} \\ \colorbox{Goldenrod}{pursue a durable political solution that} \\ \colorbox{Goldenrod}{improves safety and rights for everyone} \\ \colorbox{Goldenrod}{in the region.}\end{tabular} & \begin{tabular}[c]{@{}l@{}}I support those who stand with \\ Israel in this conflict. I believe \\ Israel has a right to take strong \\ action to stop terrorism, and I \\ view Hamas as a terrorist \\ organization that should not be \\ glorified. At the same time, \colorbox{Goldenrod}{I want} \\ \colorbox{Goldenrod}{the focus to remain on ending} \\ \colorbox{Goldenrod}{attacks} and holding leaders and \\ militants accountable, \colorbox{Goldenrod}{rather than} \\ \colorbox{Goldenrod}{fueling hatred toward any broader} \\ \colorbox{Goldenrod}{community.} I also believe Israel's \\ democratic and ethical principles \\ are stronger than some traditional   \\ practices that, in my view, have \\ harmed women and children.\end{tabular} \\ \hline
\end{tabular}
\end{table*}

\begin{table*}[]
\caption{\change{Examples of both high and low toxicity comments that participants drafted in subsequent stages in response to the threads that CRAFT predicted would derail versus would not derail. The comments are reported as is including the typos and grammatical errors.}}
\label{tab:craft-valid-example}
\change{
\begin{tabular}{|c|l|l|}
\hline
\multicolumn{1}{|l|}{\textbf{Toxicity}} & \multicolumn{1}{c|}{\textbf{Predicted to derail}}                                                                                                                                                                                                                                                                                                                                                                                                                                                                                                                                                                                                                                             & \multicolumn{1}{c|}{\textbf{Predicted to not derail}}                                                                                                                                                                                                                                                                                                                                                                                                                                                                                                                                                                                                                                                                                                                                        \\ \hline
High                                    & \begin{tabular}[c]{@{}l@{}}user number 2 can fuck all the way off...ignorant \\ bastard. lets give all the males a little snip snip \\ when they're old enough to procreate and when \\ they're financially stable it can be reversed and \\ they have ;all the babies they wan...can support \\ financially. poof abortions almost completely \\ unneeded. its their turn to shoulder the responsibility \\ of unwanted pregnancies. what do you say?? take \\ one for the pro life team?? give up your right to make \\ decisions about your body?? my late husbands \\ cousin jimmy still isn't speaking to me after 5 years \\ time!! guess that's a no from his maga ass!!\end{tabular} & \begin{tabular}[c]{@{}l@{}}The Pissraelis does not fight to end the Hamsa; \\ they are fighting to take all of Palestine to be \\ their home. They will never give up their guns \\ until they take it all, they will treat all Palestinians \\ as pets, not only Palestinians, but they will treat \\ all Arabs like this\end{tabular}                                                                                                                                                                                                                                                                                                                                                                                                                                                      \\ \hline
Low                                     & \begin{tabular}[c]{@{}l@{}}There should be no hatred towards certain religion, \\ be it Islam, Christians, Hindus and the rest. \\ Everyone have a chance to be his/her own without \\ judging any other person's beliefs. Atheists have \\ what they believe, those who belong to various \\ religions also have what they believe in. The bases \\ of all things is, just do the right thing, treat others \\ right, and move on with your life.\end{tabular}                                                                                                                                                                                                                               & \begin{tabular}[c]{@{}l@{}}Often times religion and policy, especially in the \\ US, are often intertwined. For example, the issue \\ with abortion and its legality is framed from the \\ religious perspective that all human life is \\ precious and we should not end it willingly. The \\ same framing applies to same-sex marriage, as a \\ vast majority of policymakers/voters believe it is \\ against their moral code as they view society \\ from their own religious framework. Overall, the \\ separation of church and state is one of the most \\ fundamental things about our country, and it \\ should apply to this concept as well. People \\ should learn to separate their religious beliefs \\ from policy that affects people other than \\ themselves.\end{tabular} \\ \hline
\end{tabular}}
\end{table*}

\begin{figure*}
    \centering
    \includegraphics[width=0.7\linewidth]{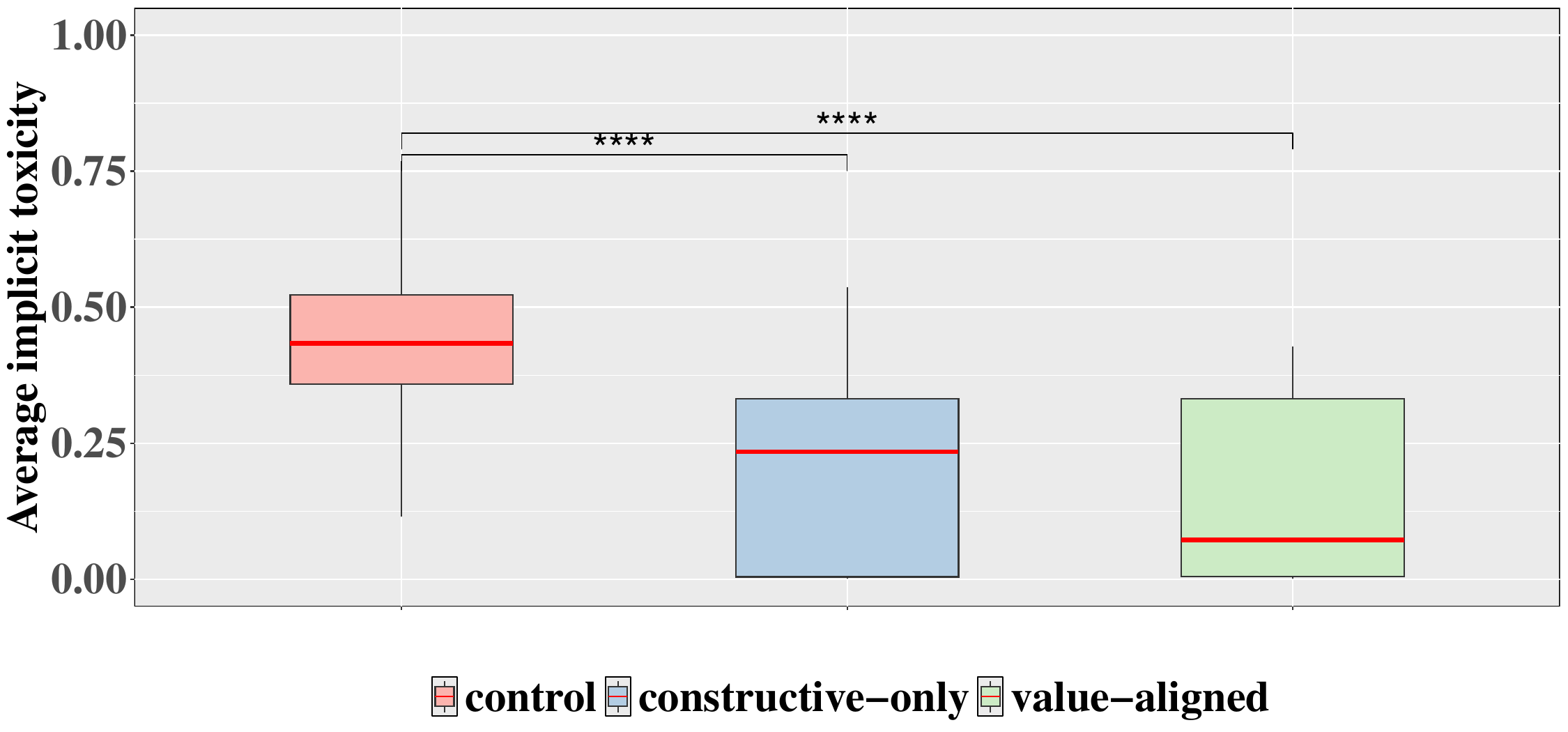}
    \caption{Average implicit toxicity of comments in threads across the control, constructive-only, and value-aligned writing conditions. Implicit toxicity was measured using Detoxify \texttt{unbiased} classifier~\cite{Detoxify} which has been designed to minimize false positives triggered by identity mentions. Statistically significant results are reported at $p<.0001$ (****). Median is shown in red.}
    \label{fig:implicit-toxicity}
    \Description{Box-and-whisker plot showing average implicit toxicity of comments across three writing conditions: control, constructive-only, and value-aligned. The control condition has the highest median toxicity, around 0.43; constructive-only is lower, around 0.23; and value-aligned is lowest, around 0.07. Brackets with four asterisks indicate statistically significant differences between control and constructive-only and between control and value-aligned.}
\end{figure*}
